\documentclass[10pt,journal,letterpaper]{IEEEtran}
\usepackage{amsmath,amssymb,amsfonts,mathtools}
\usepackage{graphicx}
\usepackage{cite}
\usepackage[dvipsnames,table]{xcolor}   
\usepackage{multirow}
\usepackage{tikz}
\usetikzlibrary{positioning,calc,decorations.pathmorphing}
\usepackage{booktabs}
\usepackage{pifont}
\usepackage{booktabs}
\usepackage{multirow}
\usepackage{graphicx}
\usepackage{array}
\usepackage{tabularx}
\usepackage{amsmath,amssymb}
\usepackage{caption}
\newcolumntype{Y}{>{\raggedright\arraybackslash}X}

\usepackage[caption=false,font=footnotesize]{subfig}
\usepackage{soul}
\usepackage[hidelinks]{hyperref}        
\usepackage{comment}
\newcommand{\ms}[2]{#1\,{\fontsize{5}{6}\selectfont$\pm$#2}}
\newcommand{\ours}[1]{\cellcolor{green!12}\textbf{#1}} 
\definecolor{cModV}{HTML}{2A6FB0} 
\definecolor{cModT}{HTML}{D98A1D} 
\definecolor{cModS}{HTML}{7B4FA6} 
\definecolor{cDoll}{HTML}{F7DDDD}
\definecolor{cDollL}{HTML}{B03030}
\definecolor{cTaskB}{HTML}{DCE6F5}
\definecolor{cTaskBL}{HTML}{3A6EA5}
\newcommand{\better}[2]{\textcolor{green!45!black}{$#1$\,#2}}
\newcommand{\worse}[2]{\textcolor{red!65!black}{$#1$\,#2}}
\usepackage{soul}
\usepackage{xcolor}
\newcommand{\modcircle}[4]{%
  \fill[#3, opacity=#4] (#1,#2) circle (0.055);
  \draw[#3, line width=0.4pt] (#1,#2) circle (0.055);
}
\newcommand{\modtriangle}[4]{%
  \fill[#3, opacity=#4] (#1-0.065,#2-0.045) -- (#1+0.065,#2-0.045) -- (#1,#2+0.075) -- cycle;
  \draw[#3, line width=0.4pt] (#1-0.065,#2-0.045) -- (#1+0.065,#2-0.045) -- (#1,#2+0.075) -- cycle;
}
\newcommand{\modsquare}[4]{%
  \fill[#3, opacity=#4] (#1-0.05,#2-0.05) rectangle (#1+0.05,#2+0.05);
  \draw[#3, line width=0.4pt] (#1-0.05,#2-0.05) rectangle (#1+0.05,#2+0.05);
}
\definecolor{cInk}{HTML}{243044}

\definecolor{cSrc}{HTML}{EAF3FF}
\definecolor{cSrcL}{HTML}{5B8CC0}
\usepackage{epigraph}
\definecolor{cEnc}{HTML}{EAF7EA}
\definecolor{cEncL}{HTML}{5FA66B}

\definecolor{cLat}{HTML}{FFF4D6}
\definecolor{cLatL}{HTML}{C99A2E}
\usepackage[most]{tcolorbox}
\definecolor{cTask}{HTML}{F6E7FF}
\definecolor{cTaskL}{HTML}{9A67B3}

\definecolor{cChn}{HTML}{E8F8FA}
\definecolor{cChnL}{HTML}{48A6B3}
\definecolor{cSky}{HTML}{BFE3F2}
\definecolor{cSun}{HTML}{F5C56B}
\definecolor{cMtn}{HTML}{6E8F7A}
\definecolor{cMtn2}{HTML}{97B6A2}
\definecolor{cRec}{HTML}{FFECEC}
\definecolor{cRecL}{HTML}{C95D5D}
\newtheorem{definition}{Definition}

\usepackage{tikz}
\usepackage[most]{tcolorbox}

\newtcolorbox{semanticbox}{
    colback=green!5,
    colframe=gray!70,
    boxrule=0.6pt,
    arc=3mm,
    left=2mm,
    right=2mm,
    top=2mm,
    bottom=2mm
}
\usepackage{algorithm}
\usepackage[noend]{algorithmic}
\usetikzlibrary{tikzmark,calc}           
\definecolor{lecol}{RGB}{234,242,255}      
\definecolor{mrcol}{RGB}{235,248,235}      
\definecolor{aocol}{RGB}{255,243,230}      
\newcommand{\srbox}[2]{{\setlength{\fboxsep}{1pt}\colorbox{#1}{#2}}}
\newcommand{\shadeblock}[3]{%
  \begin{tikzpicture}[remember picture,overlay]
    \path[fill=#1, rounded corners=1pt]
      let \p1=(pic cs:algL), \p2=(pic cs:#2), \p3=(pic cs:#3) in
      (\x1-1.7em-1pt,\y2+9pt) rectangle (\x1-1.7em+\columnwidth+1pt,\y3-3.5pt);
  \end{tikzpicture}}
\renewcommand{\footnoterule}{%
    \kern -3pt
    \hrule width 0.4\columnwidth height 0.4pt
    \kern 2.6pt
}

\begin{document}
\sethlcolor{green!30}
\title{Matryoshka Semantic Learning: Goal-Oriented Wireless Communication}
\author{%
    Mohammad Ali Vahedifar, Georgios Kokkinis, and Qi Zhang%
    \thanks{This research was supported by the TOAST project,
    funded by the European Union's Horizon Europe research and
    innovation program under the Marie Skłodowska-Curie Actions
    Doctoral Network (Grant Agreement No. 101073465), and by
    NordForsk through the Nordic University Cooperation on Edge
    Intelligence (Grant No. 168043).\\Emails: \{av, gkokkinis, qz\}@ece.au.dk}\\
    DIGIT and Department of Electrical and Computer Engineering,
    Aarhus University, Denmark
}
\maketitle

\begin{abstract}
Semantic communication seeks to transmit only task-relevant information. In practice, the available communication bandwidth, computing power, and task requirements are often unknown during model training and can change at deployment. A fixed-capacity semantic representation is therefore either over- or under-provisioned for the conditions it meets. This leads us to ask: can a single representation adapt its capacity to the task, the channel, and the device it encounters? 

Our answer is Matryoshka Semantic Learning (MSL): a nested semantic embedding where each prefix is independently sufficient for the downstream task, while later segments progressively refine the prediction. MSL adapts to the channel conditions, bandwidth and latency budgets, and device capabilities by transmitting more or fewer segments, requiring neither retraining nor extra inference computation. 

Across six tasks and three modalities, MSL leads all six tasks at $-4$\,dB SNR, and every task on which a learned baseline was measured under 50\% segment erasure. When each segment is lost with probability 0.5, MSL retains 99.0\% of its full-delivery quality on average on five tasks, compared with 88.1\% for U-DeepSC (strongest baseline). MSL uses 60\% fewer parameters and 71\% fewer GFLOPs than U-DeepSC. On a 5G New Radio link model with Rayleigh block fading, MSL matches U-DeepSC's image-classification accuracy with 50--94\% fewer radio resources over the SNR range of 0--25\,dB. \textcolor{Blue}{\href{https://github.com/Ali-Vahedifar/Matryoshka-Semantic-Learning.git}{GitHub repository.}}

\end{abstract}
\section{Introduction}
\label{sec:intro}

    \setlength{\epigraphwidth}{\columnwidth}
\epigraph{\emph{``The true art of memory is the art of attention.''}
- Samuel Johnson.}

\begin{figure}[t]
    \centering
    \includegraphics[width=\linewidth]{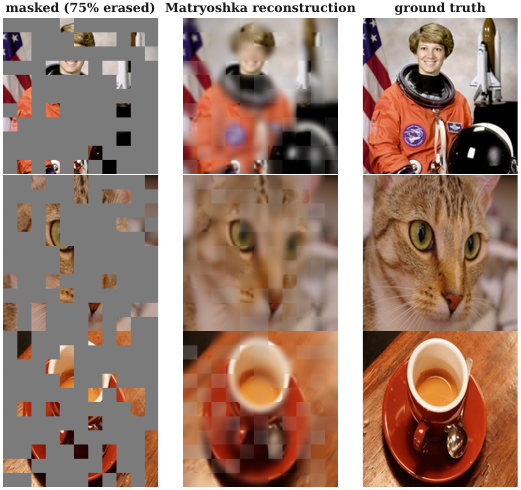}
    \caption{Image reconstruction by MSL with 75\% of the input patches masked.}
    \label{fig:imgr-gallery}
\end{figure}

Semantic communication departs from classical communication by transmitting only the information required for a downstream task rather than reconstructing the entire source \cite{gunduz2023beyond,qin2022principles,strinati2021beyond}.  Most existing semantic communication methods rely on assumptions that limit their applicability in practical wireless systems and, consequently, their real-world impact. We identify six such assumptions below, because each one motivates a design choice in Matryoshka Semantic Learning (MSL). The central idea of MSL is to encode the information a downstream task needs into a nested embedding. Fig.~\ref{fig:imgr-gallery} shows MSL's reconstructions from 25\% of the input patches.

The first assumption concerns what ``semantic'' means. Many semantic communication methods equate semantics with the latent features produced by a deep encoder \cite{xie2021deepsc,bourtsoulatze2019deepjscc,weng2021speech}. However, these features are learned representations optimized for a particular objective rather than a task-defined notion of semantic information. High activation or large feature magnitude in deep learning models does not imply that the corresponding information is essential for the downstream task. Treating the encoder output as semantics therefore conflates the representation with the information it is meant to represent. We instead define semantics directly from the task, following the query-based view of semantic information~\cite{chattopadhyay2023queries,gunduz2023beyond}: 

\begin{semanticbox}
\textbf{Semantic}: The minimal set of answers to questions about a source that leaves the task decision unchanged.
\end{semanticbox}
\noindent Under this definition, semantic content depends on the source and the task, and not on the architecture that encodes it.
The second assumption concerns how semantic information is organized within the transmitted representation. Existing methods typically learn a complete latent representation and only afterward identify the features considered most important \cite{zhang2024udeepsc,rao2021dynamicvit}. As a result, a fixed inference policy imposes semantic importance after training, leaving the representation itself unstructured. If an important feature is erased during transmission, the remaining representation provides no ordered fallback, and task performance can degrade abruptly. Instead, semantic importance should be learned during training, producing a hierarchical representation in which coarse, task-defining information precedes finer details. Such a representation supports progressive transmission and efficient adaptation to different communication budgets \cite{mortaheb2023multiresolution}.

The third assumption concerns where the deep semantic model runs. Most semantic communication methods assume the complete encoder and decoder run on the mobile device~\cite{xie2021deepsc,weng2021speech,hu2023vqvae,zhang2024udeepsc}, despite the limited computation and memory of commodity devices. Methods that acknowledge this limitation instead offload the model to semantic relays \cite{hu2023semrelay}, or edge servers \cite{jankowski2021retrieval,shao2022bottleneck}. In both cases, the model itself is fixed. MSL relaxes this trade-off in two ways. First, its encoder uses depthwise-separable convolutions, which reduce per-sample computation. Second, the transmitter sends only the leading segments that the link can afford.

The fourth assumption is that reliable semantic inference depends entirely on successful transmission of semantics. In practice, however, parts of the source or the transmitted representation may be missing because of occlusion, sensor failures, or channel erasures, yet the receiver must still complete the downstream task. A representation that is ordered by semantic importance naturally provides the foundation for robustness, but preserving performance also requires the receiver to infer missing semantic information \cite{he2022mae,hu2023vqvae}. Robustness to incomplete observations should therefore be learned during training rather than left to chance during inference.

The fifth assumption concerns timeliness. Existing systems measure it using the age of information (AoI), the time elapsed since the last received update~\cite{kaul2012aoi}. AoI, however, ignores whether that update still yields the correct task decision. An old estimate that still yields the correct decision costs nothing in task terms, yet its AoI keeps growing, and an AoI-driven policy spends channel resources to refresh it. Conversely, a fresh update that leaves the receiver wrong has a low AoI but still fails the task. Timeliness should therefore measure how long the receiver remains task-incorrect, which is the age of incorrect information (AoII)~\cite{maatouk2020aoii}.

The sixth assumption concerns the link that carries semantic information. Most semantic communication systems use an abstract channel, typically additive white Gaussian noise (AWGN)~\cite{bourtsoulatze2019deepjscc,xie2021deepsc}. A cellular network such as 5G New Radio (NR) works differently, because it carries bits. The transmitter first quantizes the message into bits and appends a cyclic redundancy check (CRC), which lets the receiver detect errors. It then packs the bits into transport blocks and sends each block with a modulation and coding scheme (MCS) chosen from the current channel quality. If a block fails the CRC, the receiver discards it, and the transmitter may resend it~\cite{3gpp38212,3gpp38214}. Each block therefore arrives either intact or not at all. Digital semantic systems already map the learned representation onto a finite constellation~\cite{tung2022deepjsccq,bo2024jointcm,xie2023robust}. However, they still send one message of fixed size, so a single failed block can ruin the whole message. The gain of semantic communication should therefore be measured in the radio resources it saves at equal task quality rather than by task metrics alone.

These observations motivate us to propose MSL: a single representation in which every ordered prefix is task-sufficient. The earliest coordinates answer the most task-deciding questions, and each additional segment only refines the answer. The intuition comes from Matryoshka dolls~\cite{kusupati2022matryoshka}: the smallest doll is already complete, and each larger shell adds detail without changing what is already inside. 

To make MSL practical, we add three optional techniques on top of the nested embedding:
\begin{enumerate}
    \item \textbf{A lightweight encoder}, which reduces computation on the device.
    \item \textbf{Masked reconstruction}, which recovers input content that never reached the encoder.
    \item \textbf{An AoII-adaptive tolerance}, which sets how many semantic segments to send. 
\end{enumerate}  
Nested learning is the core of MSL, and each technique can be added or removed without changing it.

Our contributions can be summarized:

\textbf{1) Nested semantic learning.} We propose to learn semantics as a nested embedding in which every prefix is sufficient for the task on its own and each further segment only refines the decision. A multi-prefix training objective creates this ordering, so training sets semantic importance by where a coordinate sits, rather than being ranked afterward with a separate selection module. A single trained model, therefore, adapts to any bandwidth, channel, or device budget by sending more or fewer segments, with no retraining and no extra inference computation (Section~\ref{sec: method}).
 
\textbf{2) From a semantic definition to a prefix length.} We define semantic information by the task, as the minimal set of answers that leaves the task decision unchanged, and the semantic value of an answer as the task loss it removes. The nested embedding makes these definitions computable: the minimal answer set becomes one scalar, the shortest sufficient prefix length, and the cost of stopping early becomes the summed value of the segments not yet sent (Section~\ref{sec: method}).
 
\textbf{3) Nested semantics under channel loss.} The channel can erase a segment in the middle of a prefix while later segments still arrive, and the ordering alone cannot recover the lost segment. We therefore train the decoder on prefixes with missing segments, so the embedding stays usable after such losses (Section~\ref{sec: method}). 

\textbf{4) Evaluation from an AWGN channel to a 5G NR link.} On six tasks across three modalities, MSL achieves the highest score among all reproduced methods on every task at $-4$\,dB, and it maintains this lead on the classification tasks with its shortest prefix, at most twice U-DeepSC's channel uses. It retains 96.3\% of its full-delivery quality on average over the six tasks when each segment is lost with probability 0.5. On a 5G NR link model with block fading, it needs 50--94\% fewer radio resources than U-DeepSC on image classification at equal accuracy (Section~\ref{sec:results}).

\section{Related Work}

\textbf{Semantic and Task-Oriented Communication.} The conceptual shift from reliable bit delivery to meaning- and task-oriented transmission has been articulated in several position papers and surveys \cite{strinati2021beyond,qin2022principles,shi2021semantic,kountouris2021semantics}. The most comprehensive treatment is the survey of G\"und\"uz \emph{et al.} \cite{gunduz2023beyond}, which grounds semantic communication in classical information theory: semantic fidelity as rate--distortion with a task-induced distortion measure, task-oriented transmission as remote source coding of a hidden task variable, context as decoder side information in the Wyner--Ziv sense, and multi-terminal inference through the Chief Executive Officer (CEO) problem. These works supply definitions and converse-style limits, but they do not prescribe a learned representation whose structure realizes the definitions over a physical channel. Our MSL embedding is constructed so that the query-count definition becomes a measurable prefix length, connecting this line to an operational encoder design. 

\textbf{Learned End-to-End Systems.} Deep joint source--channel coding demonstrated that jointly learned encoders and decoders outperform separate designs for wireless image delivery and degrade gracefully with channel quality \cite{bourtsoulatze2019deepjscc}, with feedback and video extensions in \cite{kurka2020deepjsccf,tung2022deepwive}. DeepSC established the analogous result for text \cite{xie2021deepsc}, followed by speech \cite{weng2021speech}. A parallel task-execution line transmits only task-relevant features for image retrieval at the edge \cite{jankowski2021retrieval}, edge inference through the information bottleneck \cite{shao2022bottleneck}, and robust discrete representations via a masked vector-quantized codebook \cite{hu2023vqvae}. These systems are trained for one modality and one or two tasks. Their latent features optimize a single objective, and the transmitted representations lack an inherent semantic ordering. Consequently, channel losses affect coordinates whose relevance to the task is unpredictable. Deep joint source--channel coding (JSCC) in particular requires full reconstruction and does not identify which components a downstream task actually needs. 

\textbf{Multi-Task and Multimodal Unification.} To avoid storing one model per task, unified models share parameters across tasks and modalities. A Transformer encoder shared by several users and tasks was proposed in~\cite{xie2022multiuser}. U-DeepSC~\cite{zhang2024udeepsc} serves six tasks across image, text, and acoustic data with one model, using task embeddings, a unified codebook, and a feature selection module (FSM) that drops feature vectors based on learned task relevance and channel noise. The FSM ranks features at the transmitter, but it does not model how task performance changes when a selected feature is erased in transit, or how much of the lost content the receiver can recover. MSL addresses both points by ordering the embedding during training and by training the decoder on erased segments.

\textbf{Nested and Successively Refinable Representations.} Matryoshka representation learning~\cite{kusupati2022matryoshka} trains one embedding whose prefixes serve classification and retrieval at several widths, and bandwidth-agile deep JSCC transmits an image in layers that refine the reconstruction~\cite{kurka2021bandwidth}. MSL adopts the nested objective of~\cite{kusupati2022matryoshka} but differs in three respects. It ties the prefix length to a task-defined measure of semantic information, it trains the decoder on prefixes punctured by the channel rather than only truncated ones, and it uses the prefix as the unit of link adaptation on a cellular link.

\textbf{Semantic Communication over Digital Links.} Digital semantic communication maps the learned representation onto a finite constellation~\cite{tung2022deepjsccq,bo2024jointcm}, and semantic coding has been combined with hybrid automatic repeat request (HARQ)~\cite{jiang2022harq}. These works use abstract channels. We instead evaluate MSL through the transport blocks, MCS, retransmissions, and scheduling of a cellular link, and measure its benefit in radio resources at equal task quality over 5G NR.

\section{Matryoshka Semantic Learning}\label{sec: method}
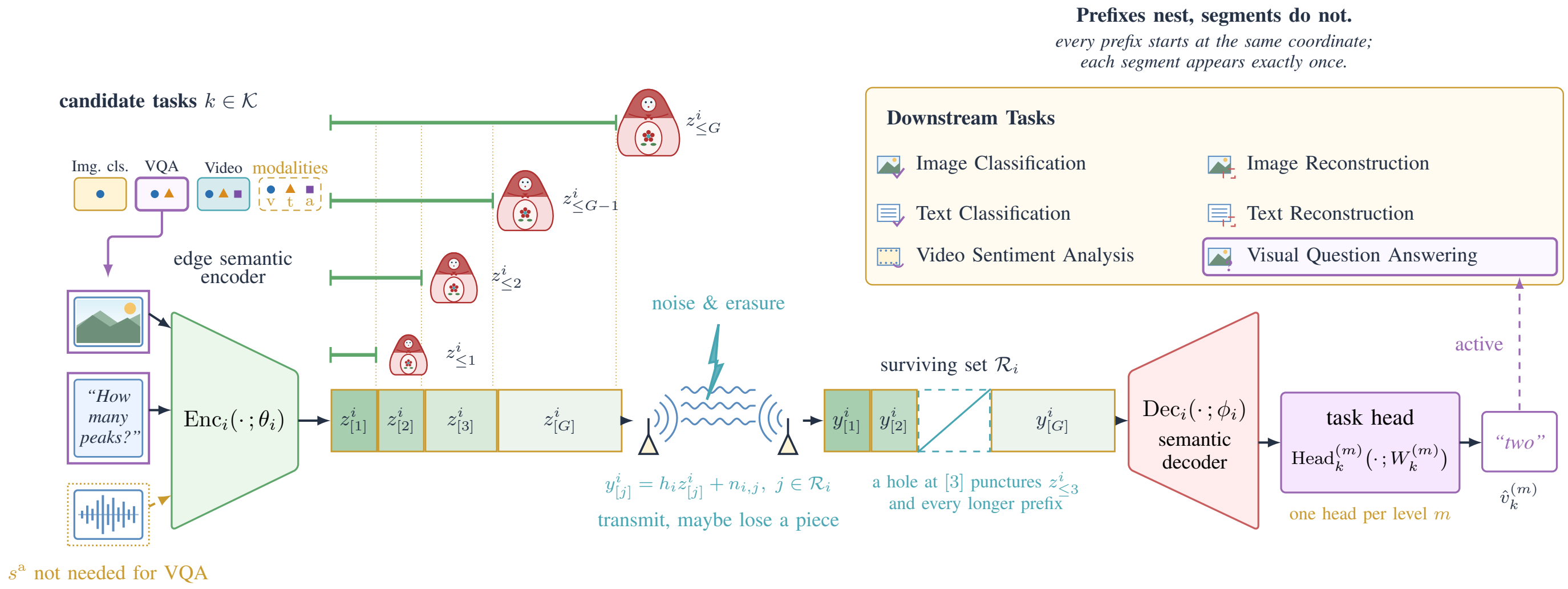
\begin{figure*}[t]
\centering
\resizebox{\textwidth}{!}{%
\begin{tikzpicture}[
  y=1.35cm,                        
  fix/.style={yscale=0.740741},     
  font=\normalsize, >=latex,
  lbl/.style={font=\small, text=cInk},
  seg/.style={draw=cLatL, line width=0.7pt, minimum height=9.5mm, inner sep=0pt},
  arr/.style={->, line width=1.0pt, draw=cInk},
  pics/doll/.style={code={
    \draw[draw=cDollL, line width=0.6pt, fill=cDoll]
      (-0.34,0) -- (0.34,0)
      .. controls (0.50,0.02) and (0.52,0.34) .. (0.40,0.55)
      .. controls (0.33,0.70) and (0.28,0.80) .. (0.24,0.87)
      .. controls (0.17,0.98) and (0.09,1.02) .. (0,1.02)
      .. controls (-0.09,1.02) and (-0.17,0.98) .. (-0.24,0.87)
      .. controls (-0.28,0.80) and (-0.33,0.70) .. (-0.40,0.55)
      .. controls (-0.52,0.34) and (-0.50,0.02) .. (-0.34,0) -- cycle;
    \begin{scope}
      \clip (-0.55,0.58) rectangle (0.55,1.10);
      \draw[draw=cDollL, line width=0.6pt, fill=cDollL!78!white]
        (-0.34,0) -- (0.34,0)
        .. controls (0.50,0.02) and (0.52,0.34) .. (0.40,0.55)
        .. controls (0.33,0.70) and (0.28,0.80) .. (0.24,0.87)
        .. controls (0.17,0.98) and (0.09,1.02) .. (0,1.02)
        .. controls (-0.09,1.02) and (-0.17,0.98) .. (-0.24,0.87)
        .. controls (-0.28,0.80) and (-0.33,0.70) .. (-0.40,0.55)
        .. controls (-0.52,0.34) and (-0.50,0.02) .. (-0.34,0) -- cycle;
    \end{scope}
    \draw[cDollL, line width=0.5pt]
      (-0.305,0.645) .. controls (-0.12,0.565) and (0.12,0.565) .. (0.305,0.645);
    \fill[cDollL] (0,0.585) -- (-0.05,0.635) -- (0.05,0.635) -- cycle;
    \fill[cDollL] (-0.045,0.575) circle (0.022);
    \fill[cDollL] ( 0.045,0.575) circle (0.022);
    \draw[draw=cDollL, line width=0.5pt, fill=white!92!cChnL] (0,0.795) circle (0.115);
    \fill[cInk]  (-0.042,0.825) circle (0.016);
    \fill[cInk]  ( 0.042,0.825) circle (0.016);
    \fill[cDoll!75!white] (-0.068,0.77) circle (0.024);
    \fill[cDoll!75!white] ( 0.068,0.77) circle (0.024);
    \fill[cDollL] (0,0.752) circle (0.014);
    \draw[draw=cDollL, line width=0.5pt, fill=cDoll!35!white]
      (0,0.27) ellipse (0.205 and 0.255);
    \fill[cEncL!80!black] (-0.075,0.175) ellipse (0.045 and 0.022);
    \fill[cEncL!80!black] ( 0.075,0.175) ellipse (0.045 and 0.022);
    \foreach \ang in {90,162,234,306,18}
      \fill[cDollL] ($(0,0.30)+(\ang:0.062)$) circle (0.034);
    \fill[cChnL] (0,0.30) circle (0.030);
  }},
  pics/antenna/.style={code={
    \draw[cInk, line width=0.9pt] (0,0) -- (0,0.55);
    \draw[cInk, line width=0.9pt, fill=cLat]
      (-0.14,0) -- (0.14,0) -- (0,0.30) -- cycle;
    \foreach \r in {0.16,0.30,0.44}
      \draw[cSrcL, line width=0.8pt] ($(0,0.55)+(-55:\r)$) arc (-55:55:\r);
  }},
  pics/photo/.style={code={
    \draw[draw=cSrcL, line width=0.8pt, fill=white, rounded corners=1.5pt] (0,0) rectangle (1.05,0.75);
    \begin{scope}
      \clip (0.035,0.035) rectangle (1.015,0.715);
      \shade[top color=cSky!55, bottom color=cSky!15] (0.035,0.30) rectangle (1.015,0.715);
      \fill[cSun] (0.86,0.58) circle (0.09);
      \fill[cMtn2] (0.035,0.32) -- (0.40,0.55) -- (0.70,0.34) -- (1.015,0.50) -- (1.015,0.05) -- (0.035,0.05) -- cycle;
      \fill[cMtn] (0.035,0.28) -- (0.28,0.48) -- (0.55,0.30) -- (0.82,0.44) -- (1.015,0.30) -- (1.015,0.05) -- (0.035,0.05) -- cycle;
    \end{scope}
  }},
  pics/wave/.style={code={
    \draw[draw=cSrcL, line width=0.8pt, fill=white, rounded corners=1.5pt] (0,0) rectangle (1.05,0.75);
    \draw[cSrcL!70!white, line width=0.5pt] (0.06,0.375) -- (0.99,0.375);
    \foreach \x/\h in {0.12/0.06,0.20/0.14,0.28/0.09,0.36/0.22,0.44/0.30,
                       0.52/0.16,0.60/0.26,0.68/0.11,0.76/0.20,0.84/0.08,0.92/0.13}
      \draw[cSrcL, line width=1.0pt] (\x,0.375-\h) -- (\x,0.375+\h);
  }},
  pics/icimg/.style={code={
    \draw[draw=cSrcL, line width=0.5pt, fill=cSky!35] (-0.17,-0.13) rectangle (0.17,0.13);
    \fill[cMtn] (-0.17,-0.13) -- (-0.02,0.05) -- (0.09,-0.04) -- (0.17,0.03) -- (0.17,-0.13) -- cycle;
    \fill[cSun] (0.09,0.075) circle (0.032);
  }},
  pics/ictxt/.style={code={
    \draw[draw=cSrcL, line width=0.5pt, fill=white] (-0.17,-0.13) rectangle (0.17,0.13);
    \foreach \y in {0.06,0.00,-0.06}
      \draw[cSrcL, line width=0.5pt] (-0.12,\y) -- (0.12,\y);
  }},
  pics/icvid/.style={code={
    \draw[draw=cSrcL, line width=0.5pt, fill=cLat] (-0.17,-0.13) rectangle (0.17,0.13);
    \foreach \x in {-0.12,-0.04,0.04,0.12}
      \fill[cSrcL] (\x,0.095) circle (0.017) (\x,-0.095) circle (0.017);
  }},
  pics/mkcls/.style={code={
    \draw[cTaskL, line width=0.9pt] (-0.08,0.01) -- (-0.02,-0.06) -- (0.09,0.08);
  }},
  pics/mkrec/.style={code={
    \draw[draw=cRecL, line width=0.6pt, dashed] (-0.09,-0.07) rectangle (0.09,0.07);
  }},
  pics/mkq/.style={code={
    \node[font=\scriptsize\bfseries, text=cTaskL, inner sep=0pt] at (0,0) {?};
  }},
  pics/mksmile/.style={code={
    \draw[cTaskL, line width=0.7pt] (-0.075,0.03) arc (200:340:0.08);
  }},
]

\node[lbl] at (1.30,3.85) {\textbf{candidate tasks} $k \in \mathcal{K}$};
\begin{scope}[shift={(0,2.60)}, fix]
  \draw[cLatL, line width=0.6pt, fill=cLat, rounded corners=2pt] (0,0) rectangle ++(0.80,0.50);
  \node[lbl] at (0.40,0.66) {\scriptsize Img.\ cls.};
  \modcircle{0.40}{0.25}{cModV}{1}
  \draw[cTaskL, line width=1.1pt, fill=cTask!35!white, rounded corners=2pt] (0.95,0) rectangle ++(0.80,0.50);
  \node[lbl] at (1.35,0.66) {\scriptsize VQA};
  \modcircle{1.24}{0.25}{cModV}{1}
  \modtriangle{1.46}{0.25}{cModT}{1}
  \draw[cChnL, line width=0.6pt, fill=cChnL!22!white, rounded corners=2pt] (1.90,0) rectangle ++(0.80,0.50);
  \node[lbl] at (2.30,0.66) {\scriptsize Video};
  \modcircle{2.08}{0.25}{cModV}{1}
  \modtriangle{2.30}{0.25}{cModT}{1}
  \modsquare{2.52}{0.25}{cModS}{1}
  \draw[cLatL, line width=0.5pt, densely dashed, rounded corners=2pt] (2.85,0) rectangle (3.80,0.50);
  \node[lbl, text=cLatL] at (3.33,0.66) {\footnotesize modalities};
  \modcircle{3.03}{0.32}{cModV}{1}
  \node[font=\scriptsize, text=cLatL] at (3.03,0.13) {$\mathrm{v}$};
  \modtriangle{3.33}{0.32}{cModT}{1}
  \node[font=\scriptsize, text=cLatL] at (3.33,0.13) {$\mathrm{t}$};
  \modsquare{3.63}{0.32}{cModS}{1}
  \node[font=\scriptsize, text=cLatL] at (3.63,0.13) {$\mathrm{a}$};
\end{scope}
\draw[cTaskL, line width=1.0pt, rounded corners=2pt, ->]
  (1.35,2.60) -- (1.35,2.30) -- (0.52,2.30) -- (0.52,1.83);

\begin{scope}[shift={(0,1.05)}, fix]
  \pic[fix] {photo};
  \draw[cTaskL, line width=1.0pt] (-0.10,-0.10) rectangle (1.15,0.85);
\end{scope}
\begin{scope}[shift={(0,-0.05)}, fix]
  \draw[cSrcL, line width=0.7pt, fill=cSrc, rounded corners=1.5pt] (0,-0.22) rectangle (1.05,0.97);
  \node[align=center, text width=0.86cm, inner sep=0pt, font=\footnotesize, text=cInk] at (0.525,0.375)
     {\emph{``How many peaks?''}};
  \draw[cTaskL, line width=1.0pt] (-0.10,-0.32) rectangle (1.15,1.07);
\end{scope}
\begin{scope}[shift={(0,-1.15)}, fix]
  \pic[fix] {wave};
  \draw[cLatL, line width=0.7pt, densely dotted] (-0.10,-0.10) rectangle (1.15,0.85);
\end{scope}
\node[lbl, text=cLatL] at (0.52,-1.55) {$s^{\mathrm{a}}$ not needed for VQA};

\draw[cEncL, line width=0.8pt, fill=cEnc, rounded corners=2pt]
  (1.50,1.45) -- (3.45,0.75) -- (3.45,-0.35) -- (1.50,-1.05) -- cycle;
\node[align=center] at (2.47,0.20) {$\mathrm{Enc}_i(\cdot\,;\theta_i)$};
\node[lbl, align=center] at (2.45,1.95) {edge semantic\\[-2pt]encoder};
\draw[arr] (1.15,1.42) -- (1.50,1.25);
\draw[arr] (1.15,0.32) -- (1.50,0.32);
\draw[arr, cLatL, dashed] (1.15,-0.78) -- (1.50,-0.65);

\node[seg, fill=cEncL!55, minimum width=7mm,  anchor=west] (g1) at (3.95,0.20) {};
\node[seg, fill=cEncL!38, minimum width=7mm,  anchor=west] (g2) at (g1.east) {};
\node[seg, fill=cEncL!24, minimum width=11mm, anchor=west] (g3) at (g2.east) {};
\node[seg, fill=cEncL!12, minimum width=19mm, anchor=west] (g4) at (g3.east) {};
\foreach \n/\t in {g1/{z^i_{[1]}}, g2/{z^i_{[2]}}, g3/{z^i_{[3]}}, g4/{z^i_{[G]}}}
  \node[lbl] at (\n.center) {$\t$};
\draw[arr] (3.45,0.20) -- (g1.west);

\foreach \x in {4.65,5.35,6.45,8.35}
  \draw[cLatL, line width=0.4pt, densely dotted] (\x,0.60) -- (\x,3.60);
\foreach \yy/\xend/\sc/\lab in {
    0.95/4.65/0.60/{z^i_{\le 1}},
    1.83/5.35/0.75/{z^i_{\le 2}},
    2.71/6.45/0.90/{z^i_{\le G-1}},
    3.60/8.35/1.00/{z^i_{\le G}}} {
  \draw[cEncL, line width=1.6pt] (3.95,\yy) -- (\xend,\yy);
  \draw[cEncL, line width=1.0pt] (3.95,\yy-0.09) -- (3.95,\yy+0.09);
  \draw[cEncL, line width=1.0pt] (\xend,\yy-0.09) -- (\xend,\yy+0.09);
  \pgfmathsetmacro{\dy}{\yy-0.51*\sc/1.35}
  \pic[xscale=\sc, yscale=0.740741*\sc] at (\xend+0.50,\dy) {doll};
  \node[lbl, anchor=west, font=\footnotesize] at (\xend+0.95,\yy) {$\lab$};
}

\pic[fix] at (8.85,-0.18) {antenna};
\pic[xscale=-1, fix] at (11.00,-0.18) {antenna};
\draw[arr] (g4.east) -- (8.62,0.20);
\foreach \y in {0.55,0.37,0.19}
  \draw[cSrcL, line width=0.8pt, decorate,
        decoration={snake, amplitude=0.45mm, segment length=2.6mm}]
    (9.35,\y) -- (10.50,\y);
\draw[cChnL, line width=1.0pt, fill=cChnL!85!white]
  (9.93,1.30) -- (9.79,0.86) -- (9.91,0.88) -- (9.75,0.44)
  -- (9.99,0.84) -- (9.88,0.82) -- cycle;
\node[lbl, text=cChnL] at (9.93,1.55) {noise \& erasure};
\node[lbl, text=cChnL, font=\footnotesize] at (9.93,-0.55)
  {$y^i_{[j]} = h_i z^i_{[j]} + n_{i,j},\ j\in \mathcal{R}_i$};
\node[lbl, text=cChnL] at (9.93,-0.95) {transmit, maybe lose a piece};
\draw[arr] (11.23,0.20) -- (11.55,0.20);

\node[seg, fill=cEncL!55, minimum width=7mm,  anchor=west] (r1) at (11.55,0.20) {};
\node[seg, fill=cEncL!38, minimum width=7mm,  anchor=west] (r2) at (r1.east) {};
\node[seg, draw=cChnL, dashed, fill=white, minimum width=11mm, anchor=west] (r3) at (r2.east) {};
\node[seg, fill=cEncL!12, minimum width=19mm, anchor=west] (r4) at (r3.east) {};
\draw[cChnL, line width=0.8pt] (r3.south west) -- (r3.north east);
\foreach \n/\t in {r1/{y^i_{[1]}}, r2/{y^i_{[2]}}, r4/{y^i_{[G]}}}
  \node[lbl] at (\n.center) {$\t$};
\node[lbl] at ($(r2.east)+(0.5,0.62)$) {surviving set $\mathcal{R}_i$};
\node[lbl, text=cChnL, align=center, font=\footnotesize] at (13.90,-0.62)
  {a hole at $[3]$ punctures $z^i_{\le 3}$\\ and every longer prefix};

\draw[cRecL, line width=0.8pt, fill=cRec, rounded corners=2pt]
  (16.25,0.75) -- (18.25,1.45) -- (18.25,-1.05) -- (16.25,-0.35) -- cycle;
\node[align=center] at (17.27,0.05)
  {$\mathrm{Dec}_i(\cdot\,;\phi_i)$\\[1pt]{\small semantic}\\[-2pt]{\small decoder}};
\draw[arr] (r4.east) -- (16.25,0.20);

\draw[arr] (18.25,-0.05) -- (18.60,-0.05);
\draw[cTaskL, line width=0.8pt, fill=cTask, rounded corners=2pt]
  (18.60,-0.62) rectangle (21.35,0.52);
\node[align=center] at (19.975,0.24) {task head};
\node[align=center, font=\footnotesize] at (19.975,-0.22)
  {$\mathrm{Head}^{(m)}_k\big(\cdot\,;W^{(m)}_k\big)$};
\node[lbl, text=cLatL, font=\footnotesize] at (19.975,-0.88) {one head per level $m$};

\draw[arr] (21.35,-0.05) -- (21.70,-0.05);
\draw[cTaskL, line width=0.8pt, fill=white, rounded corners=2pt]
  (21.70,-0.38) rectangle (22.85,0.30);
\node[align=center, font=\small, text=cTaskL] at (22.275,-0.04) {\emph{``two''}};
\node[lbl, font=\footnotesize] at (22.275,-0.66) {$\hat v^{(m)}_k$};

\draw[cLatL, line width=0.6pt, fill=cLat!35!white, rounded corners=3pt]
  (12.20,1.75) rectangle (22.95,4.00);
\node[lbl, anchor=west] at (12.40,3.66) {\textbf{Downstream Tasks}};
\draw[cTaskL, line width=1.0pt, fill=cTask!30!white, rounded corners=2pt]
  (17.40,1.86) rectangle (22.85,2.28);
\foreach \xx/\yy/\base/\mk/\lab in {
    12.55/3.12/icimg/mkcls/{Image Classification},
    12.55/2.57/ictxt/mkcls/{Text Classification},
    12.55/2.07/icvid/mksmile/{Video Sentiment Analysis},
    17.65/3.12/icimg/mkrec/{Image Reconstruction},
    17.65/2.57/ictxt/mkrec/{Text Reconstruction},
    17.65/2.07/icimg/mkq/{Visual Question Answering}} {
  \pic[fix] at (\xx,\yy) {\base};
  \pic[fix] at (\xx+0.15,\yy-0.10) {\mk};
  \node[lbl, anchor=west] at (\xx+0.30,\yy) {\lab};
}
\draw[cTaskL, line width=0.8pt, dashed, ->] (22.275,0.32) -- (22.275,1.84);
\node[lbl, text=cTaskL, anchor=east] at (22.15,1.08) {active};

\node[lbl, align=center] at (17.57,4.55)
  {\textbf{Prefixes nest, segments do not.}\\[1pt]
   {\footnotesize\emph{every prefix starts at the same coordinate;}}\\[-1pt]
   {\footnotesize\emph{each segment appears exactly once.}}};

\end{tikzpicture}%
}
\caption{MSL framework. \textbf{Left:} the encoder $\mathrm{Enc}_i$ turns each source into one nested semantic embedding. Segments tile the vector and are disjoint, each appearing exactly once; prefixes nest, since every one begins at the same coordinate. \textbf{Right:} the channel erases an interior segment, so the surviving set $\mathcal{R}_i$ has a hole rather than a truncated tail, and no surviving segment carries a copy of what was lost. $\mathrm{Dec}_i$ restores the erased segments from the survivors, and the level-$m$ head reads the prefix to estimate the task label. The panel lists the six downstream tasks, with the active task highlighted.}
\label{fig:overview}
\end{figure*}

\begin{table*}[t]
\centering
\caption{Summary of Notation.}
\label{tab:notation}

\footnotesize
\setlength{\tabcolsep}{4pt}
\setlength{\aboverulesep}{0.5pt}
\setlength{\belowrulesep}{0.5pt}
\renewcommand{\arraystretch}{1.05}

\begin{tabularx}{\textwidth}{@{}l X @{\hspace{4mm}} l X@{}}
\toprule
\textbf{Symbol} & \textbf{Description}
& \textbf{Symbol} & \textbf{Description} \\
\midrule

\multicolumn{4}{@{}l}{\textbf{Tasks and Modalities}} \\
$\mathcal{I},i$
& Modality set $\{\mathrm v,\mathrm t,\mathrm a\}$, index
& $\mathcal{K},k$
& Task set, active task \\

$s^i,s$
& Modality signal, source instance
& $\mathcal{I}_k$
& Modalities of task $k$ \\

$v_k,L_k$
& Task label, loss
& $\mathcal{D}_k$
& Task data distribution \\

$\hat v_k$
& Receiver's estimate
& $\hat v^{(m)}_k$
& Level-$m$ estimate \\
\midrule

\multicolumn{4}{@{}l}{\textbf{Nested Embedding}} \\
$\mathrm{Enc}_i,\theta_i$
& Encoder, parameters
& $z^i,D_i$
& Embedding, width \\

$G$
& Number of levels ($G=7$; 10 and 8 in the 5G study)
& $z^i_{[j]},d^i_j$
& Segment $j$, width \\

$z^i_{\le m}$
& Prefix of segments $1,\ldots,m$
& $\mathcal{M}_0,\mathcal{M}$
& Levels $0{:}G$, $1{:}G$ \\
\midrule

\multicolumn{4}{@{}l}{\textbf{Wireless Channel}} \\
$h_i,\sigma^2$
& Channel gain, noise variance
& $|h_i|^2/\sigma^2$
& Signal-to-noise ratio \\

$\varepsilon$
& Segment erasure probability
& $y^i_{[j]}$
& Received segment $j$ \\

$\mathcal{R}_i,\mathcal{R}$
& Modality/task survival sets
& $y^i_{\le m}|_{\mathcal{R}_i}$
& Received prefix, erased segments masked \\
\midrule

\multicolumn{4}{@{}l}{\textbf{Training and Inference}} \\
$\mathrm{Dec}_i,\phi_i$
& Restorer, parameters
& $\hat z^i_{\le m}$
& Restored prefix \\

$\mathrm{Head}^{(m)}_k,W^{(m)}_k$
& Task head, parameters
& $\Theta,\Theta^\star$
& Trainable/trained parameters \\

$R^{(m)}_k$
& Expected task risk
& $\mathcal{L},\mathcal{L}_{\mathrm{ers}}$
& Nested objective, erasure loss \\

$\tilde\varepsilon,\tilde{\mathcal{R}}_i$
& Training erasure rate, draw
& $\pi_k,w_m,\lambda_{\mathrm{ers}}$
& Task/level/erasure-loss weights \\
\midrule

\multicolumn{4}{@{}l}{\textbf{Semantic Information}} \\
$\mathcal{Q},q$
& Admissible queries, subset
& $\mathrm{Code}_q(s)$
& Query answers \\

$q^\star_k(s),H^{\mathrm{sem}}_k(s)$
& Min.\ sufficient query set, size
& $\xi,\mathcal{H}$
& Answer, available information \\

$\hat v^{\mathcal{H}}_k$
& Optimal estimate given $\mathcal{H}$
& $\Delta_k(\xi),\Delta_{k,m}$
& Answer/segment semantic value \\

$g_k(m),g_k(m\mid s)$
& Expected/instance prefix deficit
& $\eta,m^\star_k(s)$
& Tolerance, min.\ sufficient level \\
\midrule

\multicolumn{4}{@{}l}{\textbf{Input Masking}} \\
$X^i,x^i_p$
& Modality input, unit $p$
& $N_i$
& Number of input units \\

$\mu_i$
& Masking ratio
& $\mathcal{V}_i,\mathcal{P}_i$
& Visible/masked unit indices \\

$\mathcal{L}_{\mathrm{rec}},\lambda_{\mathrm{rec}}$
& Reconstruction loss, weight
& $\mathrm{Rec}_i,\psi_i$ & Reconstruction decoder, parameters \\
\midrule

\multicolumn{4}{@{}l}{\textbf{Timeliness}} \\
$t,T$
& Time slot, horizon
& $A_{\mathrm I}(t),t_{\mathrm g}(t)$
& AoI, last update generation time \\

$A(t),\nu(t)$
& AoII, last correct time
& $\eta(A),\eta_0,\kappa$
& Adaptive tolerance, scale, decay \\

$c^{\mathrm{ch}}(m)$
& Prefix channel uses
& $\bar A$
& Average AoII bound \\
\midrule

\multicolumn{4}{@{}l}{\textbf{5G NR Realization}} \\
$\beta,B(m,\beta)$
& Bits per coordinate, prefix bits
& $c,\omega$
& MCS index, operating point \\

$N_{\mathrm{RE}}(\omega)$
& Resource elements used
& $\gamma$
& Average radio SNR \\

$u_k,\bar u_k$
& Survival-pattern/expected score
& $\tau_k$
& Quality target \\

$u^{\mathrm{lost}}_k,u^{\mathrm{best}}_k$
& U-DeepSC lost/best score
& $S_k(\gamma)$
& Fraction of REs saved by MSL \\
\bottomrule
\end{tabularx}
\end{table*}

\textbf{Preliminaries.} The source produces data in up to three modalities, image, text, and acoustic, indexed by $i \in \mathcal{I} = \{\mathrm{v}, \mathrm{t}, \mathrm{a}\}$, and $s^i$ denotes the signal of modality $i$. At any time, one task $k$ from a task set $\mathcal{K}$ is active. Task $k$ uses the modalities $\mathcal{I}_k \subseteq \mathcal{I}$, consumes the source instance $s = \{s^i\}_{i \in \mathcal{I}_k}$, and has a loss $L_k$ and a task label $v_k$. The label is a class, an answer, or a sentiment for the inference tasks, and the source itself for the reconstruction tasks. Fig.~\ref{fig:overview} illustrates the framework. The transmitter encodes each active modality into one embedding,
\begin{equation}
    z^{i} = \mathrm{Enc}_i(s^{i}; \theta_i) \in \mathbb{R}^{D_i},
    \label{eq:enc}
\end{equation}
which it cuts into $G$ ordered segments $z^i_{[1]}, \dots, z^i_{[G]}$. As in a Matryoshka doll, $z^i_{[1]}$ alone is usable for the task, and each later segment refines it. The width $D_i$ depends on the modality, whereas the number of levels $G$ is shared, so one level index addresses every modality of a multimodal task. Pairs of real coordinates form one complex channel symbol, and the transmitted symbols have unit average power.
The channel erases each segment independently with probability $\varepsilon$. Writing $\mathcal{R}_i \subseteq \{1,\dots,G\}$ for the surviving segments of modality $i$, the receiver observes
\begin{equation}
    y^i_{[j]} = h_i\, z^i_{[j]} + n_{i,j}, \qquad n_{i,j} \sim \mathcal{CN}(0,\sigma^2 \mathbf{I}), \quad j \in \mathcal{R}_i,
    \label{eq:channel}
\end{equation}
where $h_i$ is the channel gain, $\sigma^2$ is the noise variance, and the SNR is $|h_i|^2/\sigma^2$.
We write $y^i_{\le m}|_{\mathcal{R}_i}$ for the received level-$m$ prefix, in which erased segments are replaced by a learned mask token. The receiver decodes the surviving segments and outputs an estimate $\hat v_k$ of $v_k$. Table~\ref{tab:notation} lists the notation.

\subsection{Definition of Semantics}
Classical communication measures information by the bits needed to reconstruct the source. We instead define semantics as a property of the source and the task: the minimal set of answers that leaves the task decision unchanged.

\begin{definition}[Semantic information]
\label{def:seminfo}
Let $\mathcal{Q}$ be a set of admissible queries about the source instance $s$, and let $\mathrm{Code}_q(s)$ denote the answers to a subset $q \subseteq \mathcal{Q}$. A semantic query set of $s$ for task $k$ is any minimal sufficient subset,
\begin{equation}
    \hspace{-2mm}q^{\star}_k(s) \in \arg\min\Big\{\, |q| : P\big(v_k \mid \mathrm{Code}_q(s)\big) = P\big(v_k \mid s\big) \,\Big\},
    \label{eq:seminfo}
\end{equation}
and the semantic information in $s$ about task $k$ is its size, $H^{\mathrm{sem}}_k(s) = |q^{\star}_k(s)|$.
\end{definition}

Definition~\ref{def:seminfo} says what the set is, but not how to build it: knowing a set is minimal does not say which answers belong in it, or in what order to gather them. In addition, we need a scoring function for each candidate answer, enabling the set in \eqref{eq:seminfo} to be assembled in descending order of value.

\begin{definition}[Semantic value]
\label{def:semval}
Let $v_k$ be the task label, $L_k$ its loss, and $\xi$ one candidate answer. The semantic value of $\xi$ is the expected reduction in task loss that $\xi$ provides beyond the answers already available,
\begin{equation}
        \Delta_k(\xi) = \mathbb{E}\big[L_k(\hat v^{\mathcal{H}}_k,\, v_k)\big]
            - \mathbb{E}\big[L_k(\hat v^{\mathcal{H}\cup\{\xi\}}_k,\, v_k)\big],
    \label{eq:semval}
\end{equation}
where $\mathcal{H}$ is the information already available and $\hat v^{\mathcal{H}}_k$ is the estimate of $v_k$ that minimizes the expected loss given $\mathcal{H}$. For classification, this estimate is the predicted distribution over labels. When $L_k$ is a strictly proper scoring rule, such as the cross-entropy, the expected loss stops decreasing exactly when the posterior stops changing. An answer with $\Delta_k(\xi)=0$ can therefore be left out of the minimal set of Definition~\ref{def:seminfo}.
\end{definition}

Semantic information is thus the smallest set of answers after which no further answer changes the task posterior. MSL approximates this set with a learned embedding whose coordinates are ordered by the semantic value they contribute.

\subsection{The Successively Refinable Semantic Embedding}

Definitions~\ref{def:seminfo} and~\ref{def:semval} describe semantics abstractly: a minimal set of answers, ordered by semantic value. We now make that concrete: a single vector whose coordinate order \emph{is} the value order, so that sending the first part of the vector answers the highest-value questions first, and truncating it anywhere withholds only the lowest-value ones. We call this the successively refinable semantic embedding, where a shorter description is a prefix of every longer one.

\subsubsection{\textbf{The embedding}}
The encoder \eqref{eq:enc} produces $G$ ordered segments,
\begin{equation}
    z^{i} = \big( z^{i}_{[1]}, \dots, z^{i}_{[G]} \big) \in \mathbb{R}^{D_i},
    \qquad \sum_{j=1}^{G} d^i_j = D_i,
    \label{eq:segments}
\end{equation}
where segment $z^i_{[j]}$ is a block of $d^i_j$ coordinates, produced in order as the encoder runs over the source. The level-$m$ prefix is
\begin{equation}
    z^{i}_{\le m} = \big( z^{i}_{[1]}, \dots, z^{i}_{[m]} \big),
    \qquad m \in \mathcal{M}_0 = \{0,1,\dots,G\},
    \label{eq:prefix}
\end{equation}
with $z^i_{\le 0} = \varnothing$ and $\mathcal{M} = \mathcal{M}_0 \setminus \{0\}$ the transmittable levels.

We identify the noiseless reception of $z^i_{\le m}$ with receiving the first $m$ semantic answers about $s^i$. Under this identification, the minimum over subsets in Definition~\ref{def:seminfo} reduces to one integer, the prefix length $m$, and choosing $m$ plays the role of choosing a point on a rate--distortion curve. The training objective below favors, but does not guarantee, a task risk that decreases with $m$ (see the discussion of \eqref{eq:delta}). The first segment holds as many coordinates as the second, and segment $j \ge 2$ holds $D_i/2^{\,G-j+1}$, so the level-$m$ prefix holds $D_i/2^{\,G-m}$ coordinates and each level doubles the prefix width. For example, with $G=7$ and $D_{\mathrm{v}} = 2048$, the image prefixes hold $32, 64, \dots, 2048$ coordinates. Raising the level extends all active modalities of the task together, so one integer sets the depth of the whole transmission.

\subsubsection{\textbf{How the loss creates the ordering}}
An ordinary embedding does not have this property, and cannot be given it after the fact. A representation trained to be task-sufficient only at its full width $D_i$ spreads task information across all coordinates jointly; every truncation destroys it, and in general, no permutation of a trained vector restores prefix sufficiency, because sufficiency of every prefix is a constraint on how information is distributed, not on how coordinates are indexed. The ordering must therefore be created by the training objective itself. We attach to every prefix length its own task head and demand that \emph{each} prefix solve the task. The trainable parameters are
\begin{equation}
    \Theta = \big\{ \theta_i \big\}_{i \in \mathcal{I}}
      \cup \big\{ \phi_i \big\}_{i \in \mathcal{I}}
      \cup \big\{ W_k^{(m)} \big\}_{k \in \mathcal{K},\, m \in \mathcal{M}_0},
    \label{eq:params}
\end{equation}
where $\theta_i$ produces the embedding, $\phi_i$ parameterizes the restorer $\mathrm{Dec}_i$, which restores the embedding prefix from the surviving segments, and $W_k^{(m)}$ reads the restored level-$m$ prefix for task $k$. The level-$0$ head sees no segment and can only emit the label prior. Collecting the per-modality surviving sets of task $k$ as $\mathcal{R} = \{\mathcal{R}_i\}_{i \in \mathcal{I}_k}$, the receiver restores the prefix of each modality from its survivors,
\begin{equation}
    \hat{z}^{i}_{\le m} = \mathrm{Dec}_i\big( y^{i}_{\le m}\big|_{\mathcal{R}_i};\, \phi_i \big),
    \label{eq:restore}
\end{equation}

and the level-$m$ head reads the restored modalities and outputs the level-$m$ estimate,
\begin{equation}
    \hat{v}^{(m)}_k
    = \mathrm{Head}^{(m)}_k\big( \{ \hat{z}^{i}_{\le m} \}_{i \in \mathcal{I}_k};\, W_k^{(m)} \big),
    \label{eq:head}
\end{equation}
so the expected task risk at prefix length $m$ is
\begin{equation}
    R^{(m)}_k(\Theta)
    = \mathbb{E}\Big[\, L_k\big( \hat{v}^{(m)}_k,\, v_k \big) \Big],
    \label{eq:prefix-risk}
\end{equation}
the expectation over $(s, v_k) \sim \mathcal{D}_k$, with $\mathcal{D}_k$ the data distribution of task $k$ over source tuples $s = \{s^i\}_{i \in \mathcal{I}_k}$ and labels, and over the erasure pattern $\mathcal{R}$ drawn from the model of \eqref{eq:channel}. The risk is therefore taken under a noisy, erasure-prone channel, not a noiseless one. The ordering protects against losing the \emph{tail} of the vector, but a channel erasure removes an interior segment while later ones arrive intact, and segment $z^i_{[j']}$ with $j' > j$ was trained to refine $z^i_{[j]}$, not to repeat it. No survivor carries a copy of what was lost. What the survivors do retain is statistical: every segment is a function of the same source, so the erased block is partially predictable from the rest, and exploiting that requires training for it. We therefore train the decoder directly on punctured prefixes, that is, prefixes with interior segments erased,
\begin{equation}
    \mathcal{L}_{\mathrm{ers}}(\Theta)
    = \mathbb{E}\Big[ \sum_{i \in \mathcal{I}_k}
      \big\| \mathrm{Dec}_i\big( y^{i}_{\le m}\big|_{\tilde{\mathcal{R}}_i};\, \phi_i \big)
      - \mathrm{sg}\big[ z^{i}_{\le m} \big] \big\|^2 \Big],
    \label{eq:ers}
\end{equation}
where the level $m$ is drawn uniformly from $\mathcal{M}$, $\tilde{\mathcal{R}}_i \subseteq \{1,\dots,m\}$ is a second, independent erasure draw at rate $\tilde{\varepsilon} = 0.5$, and $\mathrm{sg}[\cdot]$ stops the gradient. The restorer thus learns to recover the clean, power-normalized prefix, and the norm is the mean squared error per modality. The task risk \eqref{eq:prefix-risk} also passes through the restorer, under training erasures at rate 0.2, so the restorer is trained by both signals. Section~\ref{sec:results} evaluates erasure rates up to 0.7, beyond both. The embedding is trained by minimizing all of these risks at once:

\begin{tcolorbox}[colback=green!5, 
    colframe=gray!70,
    boxrule=0.2pt,
    arc=1mm,
    left=2mm,
    right=2mm,
    top=1mm,
    bottom=1mm]
\begin{align}
    &\hspace{-4mm}\mathcal{L}(\Theta)
    = \sum_{k \in \mathcal{K}} \hspace{-1mm}\pi_k
      \sum_{m \in \mathcal{M}_0} w_m \, R^{(m)}_k(\Theta)
      +\lambda_{\mathrm{ers}}\, \mathcal{L}_{\mathrm{ers}}(\Theta),
    \\
    &\hspace{-4mm}\Theta^{\star} = \arg\min_{\Theta} \mathcal{L}(\Theta),
    \label{eq:loss}
\end{align}
\end{tcolorbox}

\noindent with task priorities $\pi_k \ge 0$, $\sum_k \pi_k = 1$, prefix weights $w_m \ge 0$, $\sum_m w_m = 1$, and $\lambda_{\mathrm{ers}} > 0$ for balancing the two.

The mechanism by which \eqref{eq:loss} orders the vector is worth seeing explicitly. Segment $z^{i}_{[j]}$ is contained in every prefix of level $m \ge j$, so it appears in the risks $R^{(j)}_k, R^{(j+1)}_k, \dots, R^{(G)}_k$ and its training signal is the accumulated gradient
\begin{equation}
    \frac{\partial \mathcal{L}}{\partial z^{i}_{[j]}}
    = \sum_{k \in \mathcal{K}} \pi_k
      \sum_{m = j}^{G} w_m \,
      \frac{\partial R^{(m)}_k}{\partial z^{i}_{[j]}}
      \;+\; \lambda_{\mathrm{ers}}
      \frac{\partial \mathcal{L}_{\mathrm{ers}}}{\partial z^{i}_{[j]}}.
    \label{eq:grad}
\end{equation}
The first segment is pulled by all $G$ risks, and the last by only one. This asymmetry pushes the minimizer to place the task-deciding information in the earliest segments. The first segment must carry the best $d^i_1$-dimensional answer to the task on its own, the second must add the best refinement to it, and so on. The ordering therefore follows from the objective and is fixed during training, whereas post-hoc feature selection imposes an order on a representation trained without one. The first term of \eqref{eq:grad} orders coordinates against truncation, $m \mapsto z^i_{\le m}$. It says nothing about losing an interior segment while later ones arrive, which is what the channel does when it erases $j \in \{1,\dots,m\} \setminus \mathcal{R}_i$. The second term addresses that case.

\subsubsection{\textbf{Semantic value, deficit, and sufficiency}}
The trained embedding turns the definitions into computable quantities. Throughout this subsection, the risks are read at full delivery, $\mathcal{R}_i = \{1,\dots,m\}$, so that they measure the cost of stopping early rather than the cost of losing a segment in transit. The semantic value of the $m$-th segment is the task risk it removes,
\begin{equation}
    \Delta_{k,m} = R^{(m-1)}_k(\Theta^{\star}) - R^{(m)}_k(\Theta^{\star}),
    \qquad m \in \mathcal{M},
    \label{eq:delta}
\end{equation}
which is the learned counterpart of \eqref{eq:semval} with $\mathcal{H} = \{z^i_{\le m-1}\}_{i \in \mathcal{I}_k}$ and $\xi = \{z^i_{[m]}\}_{i \in \mathcal{I}_k}$. The heads $\hat v^{(m-1)}_k$ and $\hat v^{(m)}_k$ take the place of the loss-minimizing estimates, and both risks are read at the same $\Theta^{\star}$. Non-negativity of \eqref{eq:delta} is not automatic, since each level head in \eqref{eq:loss} is a compromise across levels rather than the individual minimizer of its own risk; it holds exactly when every level head is no worse than the truncation of its successor. The residual deficit of a length-$m$ prefix, $g_k(m)$, meaning its excess risk over the full embedding, telescopes into the value of what has not been sent,
\begin{equation}
           g_k(m) = R^{(m)}_k(\Theta^{\star}) - R^{(G)}_k(\Theta^{\star})
       = \sum_{m'=m+1}^{G} \Delta_{k,m'}.
    \label{eq:deficit}
\end{equation}
Value and deficit are two readings of the same sequence. The objective concentrates value early but does not by itself guarantee that the sequence \eqref{eq:delta} decreases monotonically.

The transmitter, however, chooses a prefix for one source instance, not for the distribution. Conditioning \eqref{eq:prefix-risk} on the instance, $R^{(m)}_k(\Theta \mid s)$, gives the instance deficit $g_k(m \mid s)$ by the same telescoping, and the shortest sufficient prefix length, which is Definition~\ref{def:seminfo} up to a tolerance $\eta$, is
\begin{equation}
m^{\star}_k(s) = \min\{\, m \in \mathcal{M} : g_k(m \mid s) \le \eta \,\}. \label{eq:mstar}
\end{equation}
\eqref{eq:deficit} and \eqref{eq:mstar} quantify the cost of \emph{stopping early}, not the cost of \emph{losing a segment in the middle}, which \eqref{eq:ers} handles instead.

\subsubsection{\textbf{Consequences of the nested structure}}
First, the task defines the transmitted object through Definition~\ref{def:seminfo}, rather than whatever features the encoder produces. Second, a coordinate's position fixes its importance during training, so the transmitter needs no ranking module at inference and sends no selection mask. Third, a single trained model offers $G$ operating points. Sending the first $m$ segments costs the deficit $g_k(m)$ in \eqref{eq:deficit}, and adapting to the channel, task, or latency budget amounts to truncating the same vector at a different segment. The prefix length $m$ is therefore the main control variable of the system, whereas the loss of interior segments, $j \in \{1,\dots,m\} \setminus \mathcal{R}_i$, is a separate robustness property handled by \eqref{eq:ers}.

\section{Realization and Enhancement Mechanisms}\label{sec: System Realization and Adaptive Mechanisms}
This section adds three techniques to the core of Section~\ref{sec: method}: a lightweight encoder, masked reconstruction, and an AoII-adaptive tolerance. Each one can be enabled or removed without changing the core objective, and Table~\ref{tab:ablation} measures each one separately. Algorithm~\ref{alg:msl} shows where each technique enters training and transmission.

\subsection{Lightweight Encoder}
The encoder runs on the edge device, so its cost must fit the device budget. Following~\cite{howard2017mobilenets}, we reduce this cost by factorizing each convolution. A standard convolution with an $r \times r$ kernel that maps $C_{\mathrm{in}}$ input channels to $C_{\mathrm{out}}$ output channels over $F$ spatial positions costs
\begin{equation}
    C_{\mathrm{std}} = r^2 C_{\mathrm{in}} C_{\mathrm{out}} F
    \label{eq:std-conv}
\end{equation}
multiply--accumulate operations, because it filters space and mixes channels in one step. A depthwise convolution instead filters each channel separately, and a pointwise $1 \times 1$ convolution then mixes the channels, at a total cost of
\begin{equation}
    C_{\mathrm{sep}} = r^2 C_{\mathrm{in}} F + C_{\mathrm{in}} C_{\mathrm{out}} F.
    \label{eq:sep-conv}
\end{equation}
The ratio of the two costs is
\begin{equation}
    \frac{C_{\mathrm{sep}}}{C_{\mathrm{std}}} = \frac{1}{C_{\mathrm{out}}} + \frac{1}{r^2},
    \label{eq:sep-ratio}
\end{equation}
so a $3 \times 3$ kernel cuts the cost by close to a factor of nine when $C_{\mathrm{out}}$ is large. In MSL, this factorization replaces the standard convolutions of the image encoder and lowers the mean cost per sample (Table~\ref{tab:ablation}).

\subsection{Masked Reconstruction for Missing Input Content}\label{sec:masked-recon}
The core objective makes the decoder robust to segments erased \emph{after} the encoder, in transit. Content can also be missing \emph{before} the encoder, for example because of occlusion or a sensor failure. The two failures differ. A channel erasure removes segments of a complete embedding, following the model of \eqref{eq:channel}. Missing input, in contrast, removes source content, so the encoder computes the embedding from an incomplete view. To handle missing input, we hide random parts of the input from the encoder during training (image patches, text tokens, or acoustic frames) and train the decoder to predict them. The encoder therefore learns how these parts relate to each other, so the embedding stays informative when some of them are missing.

Following \cite{he2022mae}, we tokenize each active modality into $N_i$ units, image patches, text tokens, or acoustic frames,
\begin{equation}
    X^{i} = \big\{ x^{i}_1, x^{i}_2, \dots, x^{i}_{N_i} \big\},
    \label{eq:tokens}
\end{equation}
and split the index set $\Omega_i = \{1,\dots,N_i\}$ at random into a
visible set and a masked set,
\begin{equation}
    \Omega_i = \mathcal{V}_i \cup \mathcal{P}_i,
    \qquad \mathcal{V}_i \cap \mathcal{P}_i = \varnothing,
    \label{eq:mask-split}
\end{equation}
where the masking ratio $\mu_i = |\mathcal{P}_i| / N_i$ is a training hyperparameter, chosen independently of the channel erasure rate $\varepsilon$. The encoder sees only the visible units,
\begin{equation}
    z^{i} = \mathrm{Enc}_i\big( X^{i}_{\mathcal{V}_i};\, \theta_i \big),
    \label{eq:enc-visible}
\end{equation}
and this is the same embedding as \eqref{eq:enc}, carrying the same segment structure: masking acts on the encoder input and leaves the ordered-prefix property untouched. A reconstruction decoder $\mathrm{Rec}_i$ reconstructs the full token set from the received prefix,
\begin{equation}
    \hat{X}^{i} = \mathrm{Rec}_i\big( \hat z^{i}_{\le m};\, \psi_i \big),
    \label{eq:decode-masked}
\end{equation}
and the auxiliary objective scores it on the masked units alone,
\begin{equation}
    \mathcal{L}_{\mathrm{rec}}(\Theta)
    = \sum_{i \in \mathcal{I}}
      \mathbb{E}\Big[\,
        \frac{1}{|\mathcal{P}_i|}
        \sum_{p \in \mathcal{P}_i} \big\| x^{i}_p - \hat{x}^{i}_p \big\|^2
      \Big],
    \label{eq:rec-loss}
\end{equation}
the expectation taken over the data, the prefix level $m$, and the random split \eqref{eq:mask-split}. Restricting the sum to $\mathcal{P}_i$ is what makes the objective informative: a unit the encoder never saw can only be predicted from the others, so the encoder must learn to encode how the units relate to each other rather than what each visible unit contains. This relational structure adds redundancy, which runs against the minimality of Definition~\ref{def:seminfo}. The two objectives are balanced by a weight $\lambda_{\mathrm{rec}}$, with task sufficiency remaining the core objective and reconstruction only shaping the embedding toward recoverable structure,
\begin{equation}
    \mathcal{L}_{\mathrm{total}}(\Theta)
    = \mathcal{L}(\Theta)
      + \lambda_{\mathrm{rec}}\, \mathcal{L}_{\mathrm{rec}}(\Theta).
    \label{eq:total-loss}
\end{equation}
Because $\mathcal{L}_{\mathrm{rec}}$ and $\mathcal{L}_{\mathrm{ers}}$ share the encoder, one representation ends up robust on both axes: incomplete at the source, and punctured in transit.

\subsection{Real-Time Transmission via Age of Incorrect Information}\label{sec:aoii}

    \begin{algorithm}[t]
\caption{MSL training and transmission for task $k$. Shaded blocks are the optional techniques of Section~\ref{sec: System Realization and Adaptive Mechanisms}: \srbox{lecol}{lightweight encoder}, \srbox{mrcol}{masked reconstruction}, and \srbox{aocol}{AoII-adaptive tolerance}. Removing every shaded block leaves the core MSL.}
\label{alg:msl}
\begin{algorithmic}[1]
\REQUIRE data $\mathcal{D}_k$, $G$, $w_m$, $\lambda_{\mathrm{ers}}$, $\lambda_{\mathrm{rec}}$, $\varepsilon$, $\tilde\varepsilon$, $\mu_i$, and $\eta$ or $(\eta_0,\kappa)$
\STATE \tikzmark{algL}\shadeblock{lecol}{le-s}{le-e}\shadeblock{mrcol}{mr1-s}{mr1-e}\shadeblock{mrcol}{mr2-s}{mr2-e}\shadeblock{aocol}{ao-s}{ao-e}\textbf{Training}
\IF{\tikzmark{le-s}lightweight encoder}
    \STATE build $\mathrm{Enc}_{\mathrm v}$ from depthwise-separable convolutions \eqref{eq:sep-conv}\tikzmark{le-e}
\ENDIF
\FOR{each minibatch $(s, v_k) \sim \mathcal{D}_k$}
  \IF{\tikzmark{mr1-s}masked reconstruction}
    \STATE split $\Omega_i$ into $\mathcal{V}_i$ and $\mathcal{P}_i$ at ratio $\mu_i$ \eqref{eq:mask-split}
    \STATE give the encoder only the visible units $X^i_{\mathcal{V}_i}$ \eqref{eq:enc-visible}\tikzmark{mr1-e}
  \ENDIF
  \STATE $z^i \gets \mathrm{Enc}_i(s^i;\theta_i)$ for $i \in \mathcal{I}_k$
    \STATE draw SNR from $\mathcal{U}(-4,4)$\,dB and $\mathcal{R}_i$ at rate 0.2
  \STATE form $y^i_{[j]}$ for $j \in \mathcal{R}_i$ by \eqref{eq:channel}
  \FOR{$m = 0,\dots,G$}
    \STATE $\hat v^{(m)}_k \gets \mathrm{Head}^{(m)}_k\big(\{\mathrm{Dec}_i(y^i_{\le m}|_{\mathcal{R}_i})\}_{i \in \mathcal{I}_k}\big)$
  \ENDFOR
  \STATE draw $m \in \mathcal{M}$ and $\tilde{\mathcal{R}}_i$ at rate $\tilde\varepsilon$, compute $\mathcal{L}_{\mathrm{ers}}$ \eqref{eq:ers}
  \STATE $\mathcal{L} \gets \sum_{m} w_m L_k(\hat v^{(m)}_k, v_k) + \lambda_{\mathrm{ers}}\mathcal{L}_{\mathrm{ers}}$
  \IF{\tikzmark{mr2-s}masked reconstruction}
    \STATE compute $\mathcal{L}_{\mathrm{rec}}$ on the masked units $\mathcal{P}_i$ \eqref{eq:rec-loss}
    \STATE $\mathcal{L} \gets \mathcal{L} + \lambda_{\mathrm{rec}}\mathcal{L}_{\mathrm{rec}}$\tikzmark{mr2-e}
  \ENDIF
  \STATE update $\Theta$ with AdamW
\ENDFOR
\STATE \textbf{Transmission at slot $t$}
\IF{\tikzmark{ao-s}AoII-adaptive tolerance}
  \STATE update $A(t)$ by \eqref{eq:aoii} from receiver feedback
  \STATE $\eta \gets \eta_0\, e^{-\kappa A(t)}$ \eqref{eq:tol-schedule}\tikzmark{ao-e}
\ENDIF
\STATE $z^i \gets \mathrm{Enc}_i(s^i(t);\theta^\star_i)$ for $i \in \mathcal{I}_k$
\STATE $m(t) \gets \min\{m \in \mathcal{M} : g_k(m \mid s(t)) \le \eta\}$ \eqref{eq:aoii-prefix}
\STATE send $z^i_{\le m(t)}$, receive $y^i_{[j]}$ for $j \in \mathcal{R}_i$
\STATE $\hat v_k(t) \gets \mathrm{Head}^{(m(t))}_k\big(\{\mathrm{Dec}_i(y^i_{\le m(t)}|_{\mathcal{R}_i})\}_{i \in \mathcal{I}_k}\big)$
\end{algorithmic}
\end{algorithm}

The decisions so far concern a single task instance. When task instances arrive in a stream from an evolving source, the transmitter must also decide how many segments to send at each time, and freshness alone is not an appropriate criterion for that decision. Let the source evolve in discrete time $t$, with modality $i$ in state $s^{i}(t)$, and let the task instance $s(t) = \{s^{i}(t)\}_{i \in \mathcal{I}_k}$ induce the task variable $v_k(t)$. The receiver holds the estimate $\hat v_k(t)$ formed from the most recent prefix it received. The age of information,
\begin{equation}
    A_{\mathrm{I}}(t) = t - t_{\mathrm{g}}(t),
    \label{eq:aoi}
\end{equation}
where $t_{\mathrm{g}}(t)$ is the generation time of the last received update, grows regardless of whether that update is still correct, so a policy driven by AoI spends channel resources refreshing estimates that are outdated but still correct. The age of incorrect information (AoII) instead grows only if the estimate is actually wrong,
\begin{equation}
    A(t)
    = \big( t - \nu(t) \big)\,
      \mathbf{1}\!\big\{ \hat{v}_k(t) \neq v_k(t) \big\},
    \label{eq:aoii}
\end{equation}
where $\nu(t)$ is the last instant at which the estimate and task variable agreed. It is zero whenever the receiver's estimate is correct, however old the data, and it grows only while the estimate is wrong. The receiver feeds back $\hat v_k(t)$. Lacking $v_k$, the transmitter uses its own noiseless full-prefix prediction $\hat v^{(G)}_k$ in its place in both $A(t)$ and $g_k(m\mid s(t))$; the true labels enter only the reported AoII and the choice of $(\eta_0,\kappa)$.

The link to the embedding is through the deficit. For the instance present at time $t$, a length-$m$ prefix leaves excess risk $g_k(m \mid s(t))$ from \eqref{eq:deficit}, and we take the probability that the receiver is task-incorrect to be non-decreasing in this deficit, since too short a prefix leaves the posterior unresolved. We therefore let the transmitted prefix length depend on how long the receiver has been wrong, tightening the sufficiency target as incorrectness persists,
\begin{equation}
m(t)
    = \min \Big\{ m \in \mathcal{M} : \;
      g_k\big( m \mid s(t) \big) \le \eta\big( A(t) \big) \Big\},
    \label{eq:aoii-prefix}
\end{equation}
where the tolerance is tightened by a decreasing schedule of the
incorrectness age,
\begin{equation}
     \eta(A) = \eta_0\, e^{-\kappa A}
    \qquad \eta_0 > 0, \quad \kappa > 0,
    \label{eq:tol-schedule}
\end{equation}
so that a receiver that is currently task-correct is judged against the nominal tolerance $\eta_0$, while one that has been incorrect for longer is held to a stricter target and must be sent a deeper prefix. Written out, the stopping rule of \eqref{eq:aoii-prefix} is $g_k(m \mid s(t)) \le \eta_0 e^{-\kappa A(t)}$. The exponential schedule is a design choice, not a derived law; comparators are reported in the GitHub repository due to space limitations. 

The design goal is to minimize the average channel cost over a horizon $T$ subject to a bound on the time-averaged incorrectness age,
\begin{equation}
    \min_{\{m(t)\}}
    \; \frac{1}{T}\sum_{t=1}^{T} c^{\mathrm{ch}}\big( m(t) \big)
    \quad \text{s.t.} \quad
    \frac{1}{T}\sum_{t=1}^{T} A(t) \le \bar{A},
    \label{eq:aoii-opt}
\end{equation}
with $\bar{A}$ the tolerated average incorrectness age and $c^{\mathrm{ch}}(m) = \tfrac{1}{2}\sum_{i \in \mathcal{I}_k} D_i / 2^{\,G-m}$ the channel uses of a level-$m$ prefix. The rule \eqref{eq:aoii-prefix} is a heuristic for \eqref{eq:aoii-opt}, not its solution. In the experiments, we tune $(\eta_0, \kappa)$ so that the rule spends the same channel uses as a fixed tolerance $\eta = 0.01$, and we compare the resulting AoII (Table~\ref{tab:ablation}).

\section{Experimental Evaluation}

\textbf{Baselines.} We compare against four semantic communication methods that span single-task and multi-task designs: DeepSC~\cite{xie2021deepsc}, MU-SC~\cite{xie2022multiuser}, VQ-VAE-SC~\cite{hu2023vqvae}, and U-DeepSC~\cite{zhang2024udeepsc}. U-DeepSC is the only baseline that covers all six tasks. We also report separate source--channel coding (SSCC) as a non-learned reference: JPEG with LDPC coding for images, UTF-8 with Turbo coding for text, and 16-bit PCM with LDPC coding for acoustic data, all at code rate $1/2$. 

\textbf{Tasks, Datasets, and Metrics.} We evaluate on the same six tasks used in prior works, spanning three modalities under the task set $\mathcal{K}$: text classification on SST-2~\cite{socher2013recursive}, text reconstruction on Europarl~\cite{koehn2005europarl}, image classification and image reconstruction on CIFAR-10~\cite{krizhevsky2009learning}, video sentiment analysis on CMU-MOSEI~\cite{zadeh2018multimodal}, and visual question answering on VQAv2~\cite{goyal2017making}. 

We score text classification, video sentiment analysis, image classification, and VQA by classification accuracy against cross-entropy training loss; we score text reconstruction by BLEU against cross-entropy training loss; and we score image reconstruction by PSNR under an MSE training loss. Each task gets its own MSL model trained under $\mathcal{L}_{\mathrm{total}}$ of \eqref{eq:total-loss}; the single-model rows of Table~\ref{tab:overhead_per_task} train one model on all six tasks with uniform $\pi_k$. Channel conditions follow the same protocol across all methods: all models are trained with an SNR drawn from $\mathcal{U}(-4,4)$\,dB for every batch, so that one model serves all SNRs without retraining. We evaluate under AWGN from $-4$ to 12\,dB, so the upper part of the sweep tests how each method extrapolates beyond its training range. We evaluate erasure robustness separately at 6\,dB, where noise is not the dominant impairment, so the loss in quality can be attributed to erasures. Each transmitted segment is lost independently with probability $\varepsilon = 0.5$, so every method loses half of its channel uses on average.

Table~\ref{tab:arch} lists the encoders, task heads, embedding widths, and message lengths of every MSL model.
    \begin{table*}[t]
\centering
\caption{Implementation of MSL behind Table~\ref{tab:erasure_per_task}: encoders, task heads, embedding widths and message length per task.}
\label{tab:arch}
\setlength{\tabcolsep}{3pt}
\footnotesize
\resizebox{\textwidth}{!}{%
\begin{tabular}{@{}l l c l c c c l c@{}}
\toprule
\textbf{Task} & \textbf{Data, input} & $\mathcal{I}_k$ & \textbf{Encoder} $\mathrm{Enc}_i$ & $D_i$ & $d^i_1$ & $c^{\mathrm{ch}}(1)$--$c^{\mathrm{ch}}(G)$ & \textbf{Task head} & \shortstack{\textbf{Params (M)}\\Tx / Rx} \\
\midrule
Text Cls. & SST-2, $\le$32 tokens & $\{\mathrm{t}\}$ & Transformer, 4\,L, 256\,d & 2{,}048 & 32 & 16--1{,}024 & MLP, 512\,d $\to$ 2 & 10.46 / 3.01 \\
Video Sent. & CMU-MOSEI, 50 frames & $\{\mathrm{t},\mathrm{a},\mathrm{v}\}$ & Conv $+$ Transformer, 2\,L, 128\,d (each) & 3$\times$512 & 3$\times$8 & 12--768 & MLP, 512\,d $\to$ score & 2.27 / 3.16 \\
Image Cls. & CIFAR-10, 32$\times$32 & $\{\mathrm{v}\}$ & Inv.-residual CNN, 4 stages & 2{,}048 & 32 & 16--1{,}024 & MLP, 512\,d $\to$ 10 & 6.07 / 3.02 \\
Text Rec. & Europarl, $\le$32 tokens & $\{\mathrm{t}\}$ & Transformer, 4\,L, 256\,d & 2{,}048 & 32 & 16--1{,}024 & Transformer dec., 4\,L, 256\,d & 11.33 / 26.30 \\
Image Rec. & CIFAR-10, 32$\times$32 & $\{\mathrm{v}\}$ & Inv.-residual CNN, 4 stages & 2{,}048 & 32 & 16--1{,}024 & Transp.-conv dec., 3 up-steps & 6.07 / 18.38 \\
VQA & VQAv2, 48$\times$48 $+$ $\le$16 tokens & $\{\mathrm{v},\mathrm{t}\}$ & CNN (v) $+$ Transformer (t) & 2$\times$2{,}048 & 2$\times$32 & 32--2{,}048 & MLP, 512\,d $\to$ 3{,}129 & 15.25 / 7.62 \\
\bottomrule
\end{tabular}}
\end{table*}

\textbf{Training Protocol.} In this section, the SNR is that of an uncoded analog link: Gaussian noise is added directly to the transmitted embedding, as in \eqref{eq:channel}. MSL ($G=7$) uses AdamW (learning rate $10^{-3}$, weight decay $0.05$, cosine decay, gradient clipping at $5$) with batch size $128$ (except $64$ for sentiment) in a single phase: the task loss at every prefix level, the erasure loss ($\tilde\varepsilon = 0.5$, with erasures at rate $0.2$ in the task loss) and $\lambda_{\mathrm{rec}}\mathcal{L}_{\mathrm{rec}}$ with $\lambda_{\mathrm{rec}}=0.5$ (on half of the samples, $50\,\%$ of image patches or $25\,\%$ of text tokens and MOSEI frames are masked) are optimized jointly from the first epoch. The AoII-adaptive tolerance is a transmission policy and is applied at test time to the trained models. Segment erasure is applied as follows. 

Each of the $G=7$ segments of MSL is lost independently with probability $0.5$, and the restorer replaces it with a learned token. This rate is a deliberate stress test. NR link adaptation selects the MCS so that a transport block fails with probability of at most about 0.1~\cite{3gpp38214}, and $\varepsilon = 0.5$ is five times that target. It therefore models severe conditions, such as a deep fade or a user at the cell edge, where the difference between a structured and an unstructured message is largest. Baselines have no segment structure, so we partition their transmitted symbol vector into $8$ contiguous blocks of equal length, each lost with probability $0.5$. All experiments run on one NVIDIA RTX PRO 6000 Blackwell GPU.

\textbf{5G NR digital link.} We also evaluate MSL over a simulated 5G NR uplink with Rayleigh block fading.

\begin{table}[!t]
\centering
\caption{5G NR link and cell model.}
\label{tab:5g_link}
\setlength{\tabcolsep}{0pt}
\renewcommand{\arraystretch}{1.0}
\scriptsize
\begin{tabular}{@{}
    >{\raggedright\arraybackslash}p{0.22\columnwidth}
    @{\hspace{1pt}}
    >{\scriptsize\raggedright\arraybackslash}p{\dimexpr0.78\columnwidth-2pt\relax}
    @{}}
\toprule
Quantizer & uniform, $\beta \in \{1,2,3,4,6,8\}$ bits, Gaussian-optimal step~\cite{max1960quantizing} \\
Transport block & CRC16 ($\le$3{,}824 bits) / CRC24A, code blocks $\le$8{,}448 bits, NR TB sizes~\cite{3gpp38212,3gpp38214} \\
MCS & TS 38.214~\cite{3gpp38214} Tables 5.1.3.1-2 and -3, QPSK to 256-QAM \\
Block errors & finite-blocklength approximation for QAM inputs~\cite{polyanskiy2010channel}, 1\,dB LDPC gap \\
Channel & Rayleigh block fading, one fade per message, no CSI; average SNR $-10$ to $25$\,dB \\
Retransmissions & none, or up to 4 transmissions with a 1-bit ACK/NACK, no soft combining \\
Numerology & 30\,kHz subcarriers, 0.5\,ms slots, 144 data REs per resource block and slot \\
Cell & UMi street canyon~\cite{3gpp38901}, 3.5\,GHz, 150\,m radius, 20\,MHz uplink, 23\,dBm, 5\,dB noise figure \\
\bottomrule
\end{tabular}
\end{table}

\textbf{From prefix to radio resources.} Quantizing each coordinate of a level-$m$ prefix to $\beta$ bits yields a message of length $B(m,\beta)$ bits,
\begin{equation}
    B(m,\beta) = \beta \sum_{i \in \mathcal{I}_k}
    \frac{D_i}{2^{\,G-m}}.
    \label{eq:5g-bits}
\end{equation}
 The number of transmitted bits is related to the channel uses in~\eqref{eq:aoii-opt} through $B(m,\beta)=2\beta c^{\mathrm{ch}}(m)$. The transmitter either puts the whole prefix in one TB or gives each segment its own TB, so that a lost TB erases only its segments, which the restorer handles as in~\eqref{eq:restore}. U-DeepSC sends one message, which arrives whole or not at all.
 The prefix length $m$, quantization resolution $\beta$, and modulation and coding scheme (MCS) index $c$ jointly define the operating point $\omega=(m,\beta,c)$, which requires $N_{\mathrm{RE}}(\omega)$ resource elements (REs). The transmitter adapts to the average radio SNR $\gamma$ without instantaneous CSI. Table~\ref{tab:5g_link} summarizes the link and cell parameters.

The prefix length $m$, the quantization resolution $\beta$, the MCS index $c$, and the TB mapping $\rho$ jointly define the operating point $\omega=(m,\beta,c,\rho)$, which occupies $N_{\mathrm{RE}}(\omega)$ resource elements (REs). Each message sees one Rayleigh fade, shared by all its TBs and unknown to the transmitter, which adapts to the average radio SNR $\gamma$ only. A TB fails with the probability given by the finite-blocklength approximation~\cite{polyanskiy2010channel}, with a 1\,dB margin for practical LDPC codes. Table~\ref{tab:5g_link} summarizes the link and cell parameters.
\textbf{Models.} The 5G study uses different models from Tables~\ref{tab:erasure_per_task} and~\ref{tab:matched}. Each method serves image classification, text classification, video sentiment, and VQA with one unified model, trained by us with the same budget; MSL uses $G=10$ segments and the lightweight image encoder. Image reconstruction gets a dedicated model per method: MSL uses $G=8$ segments, a ViT-S/4 encoder, and an 11-layer Transformer decoder, matching the 40.8\,M parameters of U-DeepSC's model, and its loss weights the full message three times as much as each shorter prefix. For every model, the receiver is fine-tuned on quantized embeddings with the encoder frozen. Table~\ref{tab:5g_models} lists each model's full-message quality. The unified U-DeepSC is weaker than its per-task version on image classification (34.5 vs.\ 50.7\%) and stronger on VQA (42.2 vs.\ 32.7\%). Text reconstruction is left out, because corpus-level BLEU is not an average of per-instance scores, which~\eqref{eq:5g-quality} requires.

\begin{table}[!t]
\centering
\caption{Full-message quality of the 5G models, quantized to 8 bits.}
\label{tab:5g_models}
\footnotesize
\begin{tabular*}{\columnwidth}{@{\extracolsep{\fill}}l c c@{}}
\toprule
Task (metric) & U-DeepSC & MSL \\
\midrule
Image classification (acc., \%) & 34.5 & \textbf{93.3} \\
Text classification (acc., \%) & 77.3 & \textbf{79.7} \\
Video sentiment (acc., \%) & 76.3 & \textbf{84.4} \\
VQA (acc., \%) & 42.2 & \textbf{46.2} \\
Image reconstruction$^{\ast}$ (PSNR, dB) & 25.6 & \textbf{25.8} \\
\bottomrule
\end{tabular*}
\par\smallskip
\parbox{\columnwidth}{\scriptsize $^{\ast}$Dedicated model per method; the other four tasks share one unified model per method.}
\end{table}
\begin{table*}[t]
\centering
\caption{Per-task performance. AWGN rows: mean $\pm$ standard deviation over independently trained seeds for the baselines (1--10 seeds per cell), each at its epoch with the best 12\,dB test score, and one $G=7$ model per task for MSL under the same rule, $\pm$ over ten noise draws. Erasure rows, at 6\,dB: every method is one trained model (seed 0), $\pm$ over ten draws of the noise and the erasures. {\ding{55}}: outside the method's task scope. --: not measured. Best results are \hl{\textbf{bold}}.}
\label{tab:erasure_per_task}
\setlength{\tabcolsep}{2.5pt}
\resizebox{\textwidth}{!}{%
\begin{tabular}{l cc cc cc cc cc cc}
\toprule
& \multicolumn{2}{c}{\textbf{Text Cls.} {\footnotesize$\{\mathrm{t}\}$}}
& \multicolumn{2}{c}{\textbf{Video Sent.} {\footnotesize$\{\mathrm{t},\mathrm{a},\mathrm{v}\}$}}
& \multicolumn{2}{c}{\textbf{Image Cls.} {\footnotesize$\{\mathrm{v}\}$}}
& \multicolumn{2}{c}{\textbf{Text Rec.} {\footnotesize$\{\mathrm{t}\}$}}
& \multicolumn{2}{c}{\textbf{Image Rec.} {\footnotesize$\{\mathrm{v}\}$}}
& \multicolumn{2}{c}{\textbf{VQA} {\footnotesize$\{\mathrm{v},\mathrm{t}\}$}} \\
\textbf{Method}
& \multicolumn{2}{c}{Acc.\ (\%)} & \multicolumn{2}{c}{Acc.\ (\%)}
& \multicolumn{2}{c}{Acc.\ (\%)} & \multicolumn{2}{c}{BLEU}
& \multicolumn{2}{c}{PSNR (dB)} & \multicolumn{2}{c}{Acc.\ (\%)} \\
\cmidrule(lr){2-3}\cmidrule(lr){4-5}\cmidrule(lr){6-7}\cmidrule(lr){8-9}\cmidrule(lr){10-11}\cmidrule(lr){12-13}
\multicolumn{13}{l}{\textbf{AWGN, no erasure; low ${}=-4$\,dB, high ${}=12$\,dB}} \\
& low & high & low & high & low & high & low & high & low & high & low & high \\
\midrule
Conventional (SSCC)
& \ms{49.1}{0.0} & \ours{\ms{81.5}{0.5}} & \ms{60.3}{8.1} & \ms{82.9}{0.9} & \ms{10.0}{0.0} & \ms{92.2}{0.2} & 0.000 & \ours{1.000} & \ms{12.50}{0.00} & \ours{\ms{36.15}{0.00}} & \ms{24.0}{0.0} & \ours{\ms{49.9}{0.1}} \\
DeepSC~\cite{xie2021deepsc}
& {\ding{55}} & {\ding{55}} & {\ding{55}} & {\ding{55}} & {\ding{55}} & {\ding{55}} & \ms{0.127}{0.004} & \ms{0.757}{0.026} & {\ding{55}} & {\ding{55}} & {\ding{55}} & {\ding{55}} \\
MU-SC~\cite{xie2022multiuser}
& {\ding{55}} & {\ding{55}} & {\ding{55}} & {\ding{55}} & {\ding{55}} & {\ding{55}} & {\ding{55}} & {\ding{55}} & {\ding{55}} & {\ding{55}} & \ms{33.1}{0.1} & \ms{39.9}{0.1} \\
VQ-VAE-SC~\cite{hu2023vqvae}
& {\ding{55}} & {\ding{55}} & {\ding{55}} & {\ding{55}} & \ms{10.0}{0.0} & \ms{86.4}{0.2} & {\ding{55}} & {\ding{55}} & \ms{11.41}{0.25} & \ms{22.04}{0.08} & {\ding{55}} & {\ding{55}} \\
U-DeepSC (reproduced)
& \ms{72.8}{9.1} & \ms{73.6}{9.6} & \ms{79.1}{5.9} & \ms{81.3}{6.7} & \ms{34.9}{5.6} & \ms{44.0}{7.7} & \ms{0.161}{0.009} & \ms{0.999}{0.001} & \ms{19.01}{0.02} & \ms{24.47}{0.11} & \ms{30.6}{0.5} & \ms{32.3}{0.4} \\
U-DeepSC~\cite{zhang2024udeepsc} (paper)
& 76.7 & 89.2 & 65.5 & 78.9 & 58.7 & 86.2 & 0.38 & 0.94 & 19.7 & 31.8 & 23.0 & 50.1 \\
MSL (ours)
& \ours{\ms{80.2}{0.5}} & \ms{80.5}{0.1} & \ours{\ms{83.5}{0.2}} & \ours{\ms{83.7}{0.1}} & \ours{\ms{93.7}{0.1}} & \ours{\ms{93.8}{0.0}} & \ours{\ms{0.486}{0.004}} & \ms{0.644}{0.003} & \ours{\ms{19.28}{0.00}} & \ms{20.01}{0.00} & \ours{\ms{45.4}{0.1}} & \ms{46.4}{0.0} \\
\midrule
\multicolumn{13}{l}{\textbf{Segment erasure at SNR${}=6$\,dB: all segments delivered, against each segment lost with probability 0.5}} \\
& all & 50\% erasure & all & 50\% erasure & all & 50\% erasure & all & 50\% erasure & all & 50\% erasure & all & 50\% erasure \\
\midrule
DeepSC~\cite{xie2021deepsc}
& {\ding{55}} & {\ding{55}} & {\ding{55}} & {\ding{55}} & {\ding{55}} & {\ding{55}} & \ms{0.697}{0.026} & -- & {\ding{55}} & {\ding{55}} & {\ding{55}} & {\ding{55}} \\
MU-SC~\cite{xie2022multiuser}
& {\ding{55}} & {\ding{55}} & {\ding{55}} & {\ding{55}} & {\ding{55}} & {\ding{55}} & {\ding{55}} & {\ding{55}} & {\ding{55}} & {\ding{55}} & \ms{39.8}{0.0} & \ms{34.8}{0.0} \\
VQ-VAE-SC~\cite{hu2023vqvae}
& {\ding{55}} & {\ding{55}} & {\ding{55}} & {\ding{55}} & \ms{86.6}{0.0} & \ms{55.5}{0.4} & {\ding{55}} & {\ding{55}} & \ms{22.05}{0.00} & \ms{17.28}{0.03} & {\ding{55}} & {\ding{55}} \\
U-DeepSC~\cite{zhang2024udeepsc}
& \ms{78.5}{0.4} & \ms{78.0}{0.4} & \ms{82.2}{0.2} & \ms{76.1}{0.6} & \ms{50.3}{0.2} & \ms{43.9}{0.5} & \ours{\ms{0.997}{0.001}}  & -- & \ours{\ms{23.68}{0.00}} & \ms{15.85}{0.03} & \ms{32.6}{0.0} & \ms{30.8}{0.0} \\
MSL (ours)
& \ours{\ms{80.3}{0.2}} & \ours{\ms{80.0}{0.4}} & \ours{\ms{83.8}{0.2}} & \ours{\ms{83.6}{0.2}} & \ours{\ms{93.9}{0.0}} & \ours{\ms{93.2}{0.1}} & \ms{0.627}{0.004} & \ours{\ms{0.520}{0.005}} & \ms{19.95}{0.00} & \ms{19.50}{0.01} & \ours{\ms{46.3}{0.0}} & \ours{\ms{45.6}{0.0}} \\
\bottomrule
\end{tabular}}
\par\smallskip
\parbox{\textwidth}{\scriptsize
All rows except U-DeepSC (paper) are trained and evaluated by us under one protocol (training SNR $\mathcal{U}(-4,4)$\,dB, full message). SSCC needs 2--1{,}365 times as many channel uses as MSL's full message for its scores. Erasure: MSL loses each of its 7 segments with probability 0.5, and the other methods' messages are cut into 8 equal parts, each lost with probability 0.5 (the decoder receives zeros), so every method loses half of its channel uses on average.}
\end{table*}
\begin{figure*}[t]
  \centering
  \includegraphics[width=\textwidth]{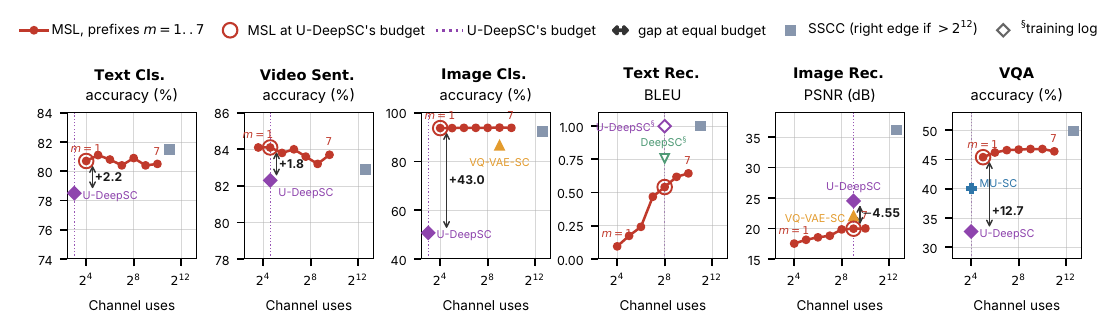}
  \caption{Task quality versus channel uses at 12\,dB, where the dotted line marks U-DeepSC's budget, arrows show the gap between U-DeepSC and the MSL prefix circled at that budget, and SSCC budgets above $2^{12}$ are drawn at the right edge.}
  \label{fig:rate_quality}
\end{figure*}

\textbf{Operating point.} The expected task quality is
\begin{equation}
    \bar{u}_k(\omega,\gamma) = \sum_{\mathcal{R} \subseteq \{1,\dots,m\}} P(\mathcal{R} \mid \omega,\gamma)\, u_k(m,\beta,\mathcal{R}),
    \label{eq:5g-quality}
\end{equation}
where $u_k(m,\beta,\mathcal{R})$ is the mean test score with survivors $\mathcal{R}$ and $P(\mathcal{R}\mid\omega,\gamma)$ the probability of that pattern, averaged over the fade shared by all TBs of the message. For a quality target $\tau_k$, the transmitter selects the cheapest operating point that meets it,
\begin{equation}
    \omega^{\star}_k(\gamma) = \arg\min_{\omega}\; N_{\mathrm{RE}}(\omega)
    \quad \text{s.t.} \quad \bar{u}_k(\omega,\gamma) \ge \tau_k,
    \label{eq:5g-select}
\end{equation}
the digital counterpart of the sufficiency rule~\eqref{eq:mstar}. MSL jointly optimizes $m$, $\beta$, $c$, and $\rho$, whereas U-DeepSC optimizes only $\beta$ and $c$. We compare the two methods by the share of radio resources that MSL saves,
\begin{equation}
    S_k(\gamma) = 1 - \frac{N_{\mathrm{RE}}\big(\omega^{\star}_{k,\mathrm{MSL}}(\gamma)\big)}
                           {N_{\mathrm{RE}}\big(\omega^{\star}_{k,\mathrm{U\text{-}DeepSC}}(\gamma)\big)},
    \label{eq:5g-saving}
\end{equation}
which equals the share of bandwidth saved at a fixed message rate.

\textbf{Quality targets.} Since MSL's peak performance exceeds that of U-DeepSC on most tasks, we derive common quality targets from U-DeepSC for comparison. Let $u_k^{\mathrm{best}}$ and $u_k^{\mathrm{lost}}$ denote its best successful-delivery score and message-loss score, respectively. We set
\begin{equation}
    \tau_k = u^{\mathrm{lost}}_k + 0.9\,\big(u^{\mathrm{best}}_k - u^{\mathrm{lost}}_k\big).
    \label{eq:5g-target}
\end{equation}
Meeting $\tau_k$ requires a TB error probability of at most 0.1 for U-DeepSC, consistent with the NR CQI criterion~\cite{3gpp38214}. For image reconstruction, we adopt a fixed target of 20\,dB PSNR following~\cite{thomos2006wireless}. Table~\ref{tab:5g_fading} lists all task-specific targets.

\section{Results \& Discussion}\label{sec:results}

\subsection{Overall Comparison}

Table~\ref{tab:erasure_per_task} reports per-task quality, and Fig.~\ref{fig:rate_quality} shows the channel uses each method spends to reach it. MSL uses the channel better than U-DeepSC. With its shortest prefix that covers U-DeepSC's budget (at most twice that budget, Table~\ref{tab:matched}), MSL still beats U-DeepSC at 12\,dB on four tasks: text classification (80.7 vs.\ 78.5\,\%), video sentiment (84.1 vs.\ 82.3\,\%), image classification (93.7 vs.\ 50.7\,\%), and VQA (45.4 vs.\ 32.7\,\%). SSCC, in turn, needs 2--1{,}365 times MSL's channel uses. With the full message, MSL leads all six tasks at $-4$\,dB and leads every learned method on these four tasks at 12\,dB. However, MSL trails on reconstruction at 12\,dB. U-DeepSC leads both reconstruction tasks, DeepSC exceeds MSL on text reconstruction (0.757 vs.\ 0.644 BLEU), and VQ-VAE-SC exceeds it on image reconstruction (22.04 vs.\ 20.01\,dB).

Table~\ref{tab:overhead_per_task} compares the computation each system needs. Deployed as one model per task, MSL needs 2.5$\times$ fewer parameters (112.9 vs.\ 282.1\,M) and 3.4$\times$ fewer GFLOPs per sample (0.55 vs.\ 1.88) than U-DeepSC. As a single model for all six tasks, MSL is the larger one (96.3 vs.\ 46.4\,M parameters, 2.48 vs.\ 1.78 GFLOPs), and 37.2\,M of its parameters belong to the autoregressive text decoder. The channel cost, in contrast, is not fixed by the architecture. The policy of \eqref{eq:aoii-prefix} picks a prefix length for each instance. One trained MSL model can therefore run at any of the $G$ channel costs $c^{\mathrm{ch}}(m)$ in Fig.~\ref{fig:rate_quality}, whereas each baseline always sends the same number of channel uses for a given task.

\begin{table}[t]
\centering
\caption{System cost. The best block is \hl{\textbf{bold}}.}
\label{tab:overhead_per_task}
\begin{tabular}{@{}l c ccc@{}}
\toprule
\textbf{Method} & \shortstack{Tasks\\{\ }}
& \shortstack{Par.\\(M)$\downarrow$} & \shortstack{GFLOPs\\$\downarrow$} & \shortstack{GPU\\h$\downarrow$} \\
\midrule
\multicolumn{5}{@{}l}{\textit{One model per task} (six models) --- \textbf{mutually comparable}} \\
U-DeepSC~\cite{zhang2024udeepsc} {\footnotesize$\{\mathrm{v},\mathrm{t},\mathrm{a}\}$}
& 6 & 282.1 & 1.88 & 24.9 \\
MSL (ours) {\footnotesize$\{\mathrm{v},\mathrm{t},\mathrm{a}\}$}
& 6 & \ours{112.9} & \ours{0.55} & \ours{24.3} \\
\midrule
\multicolumn{5}{@{}l}{\textit{One model for all six tasks} --- \textbf{mutually comparable}} \\
U-DeepSC~\cite{zhang2024udeepsc} {\footnotesize$\{\mathrm{v},\mathrm{t},\mathrm{a}\}$}
& 6 & \ours{46.4} & \ours{1.78} & \ours{3.2} \\
MSL (ours) {\footnotesize$\{\mathrm{v},\mathrm{t},\mathrm{a}\}$}
& 6 & 96.3& 2.48 & \ms{15.4}{2.1} \\
\bottomrule
\end{tabular}
\par\smallskip
\parbox{\columnwidth}{\scriptsize
Par.: parameters used at inference, summed over a method's models (MSL trains its masked-reconstruction decoders on top). Per-task rows: MSL's $G=7$ models and U-DeepSC's models of Table~\ref{tab:erasure_per_task}. GPU h: training wall time from the logs, on GPUs shared between runs, so indicative; single MSL model: mean $\pm$ sd over three seeds, U-DeepSC one run of the same 30\,M training samples.}
\end{table}

\begin{figure*}[!t]
  \centering
  \includegraphics[width=\textwidth]{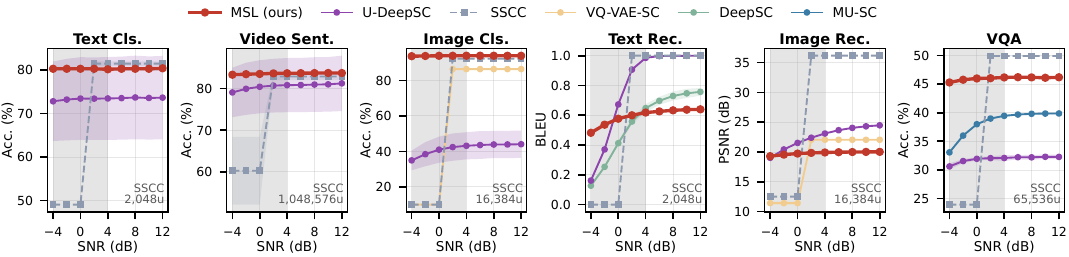}
  \caption{Task performance versus SNR under AWGN. Grey band: training SNR range $\mathcal{U}(-4,4)$\,dB. Baselines appear on the tasks they were designed for; bands are $\pm1$ standard deviation over seeds.}
  \label{fig:snr-sweep}
\end{figure*}

The device cost also depends on the prefix length, because the encoder stops after sending the segments it must (Table~\ref{tab:compute}). From $m=1$ to $m=7$, the FLOPs per sample grow by $1.16$--$2.14\times$, and the latency on four CPU threads grows from 0.7 to 2.3\,ms on text classification and from 3.0 to 4.0\,ms on image classification. The growth is modest, so most of the cost does not depend on $m$.
    \begin{table}[t]
\centering
\caption{Cost per sample versus prefix length (batch size 1), with latency measured on four CPU threads.}
\label{tab:compute}
\footnotesize
\setlength{\tabcolsep}{3pt}
\begin{tabular*}{\columnwidth}{@{\extracolsep{\fill}}l ccc cc@{}}
\toprule
& \multicolumn{3}{c}{\textbf{GFLOPs}} & \multicolumn{2}{c}{\textbf{CPU latency (ms)}} \\
\cmidrule(lr){2-4}\cmidrule(l){5-6}
\textbf{Task} & $m=1$ & $m=7$ & ratio & $m=1$ & $m=7$ \\
\midrule
Text cls.   & 0.104 & 0.222 & 2.14$\times$ & 0.7 & 2.3 \\
Video sent. & 0.099 & 0.180 & 1.82$\times$ & 1.3 & 2.5 \\
Image cls.  & 0.367 & 0.457 & 1.24$\times$ & 3.0 & 4.0 \\
Text rec.   & 0.755 & 0.880 & 1.16$\times$ & 15.8 & 19.4 \\
Image rec.  & 0.455 & 0.551 & 1.21$\times$ & 3.7 & 6.2 \\
VQA         & 0.880 & 1.131 & 1.29$\times$ & 5.3 & 7.6 \\
\bottomrule
\end{tabular*}
\end{table}

Table~\ref{tab:matched} compares the two at matched length. On video sentiment, both use 24 channel uses. On text classification, image classification, and VQA, MSL's first segment uses 16 or 32 channel uses, twice U-DeepSC's budget. MSL still leads on all four tasks at both SNRs, by up to 49.7 points on image classification at $-4$\,dB (88.9 vs.\ 39.2\%). Its lead on the classification tasks therefore does not come from its full message, which is up to 128 times U-DeepSC's. Image reconstruction is the exception. At an equal budget of 512 channel uses, U-DeepSC leads by 0.26\,dB at $-4$\,dB and by 4.55\,dB at 12\,dB. Fig.~\ref{fig:rate_quality} shows the whole picture: one MSL model covers seven operating points, whereas every baseline occupies a single point.

\begin{table}[t]
\centering
\caption{Quality at matched channel uses, with MSL at its shortest prefix that has at least U-DeepSC's channel uses.}
\label{tab:matched}
\footnotesize
\setlength{\tabcolsep}{3pt}
\begin{tabular*}{\columnwidth}{@{\extracolsep{\fill}}l c cc cc@{}}
\toprule
& \textbf{Channel uses} & \multicolumn{2}{c}{$-4$\,dB} & \multicolumn{2}{c}{12\,dB} \\
\cmidrule(lr){3-4}\cmidrule(l){5-6}
\textbf{Task} & MSL / U-DeepSC & MSL & U-DeepSC & MSL & U-DeepSC \\
\midrule
Text cls.\ (\%)   & 16 / 8     & \ours{79.9} & 77.4 & \ours{80.7} & 78.5 \\
Video sent.\ (\%) & 24  / 24    & \ours{81.8} & 80.2 & \ours{84.1} & 82.3 \\
Image cls.\ (\%)  & 16  / 8     & \ours{88.9} & 39.2 & \ours{93.7} & 50.7 \\
VQA (\%)          & 32 / 16    & \ours{39.1} & 31.0 & \ours{45.4} & 32.7 \\
Image rec.\ (dB)  & 512 / 512  & 18.77 & \ours{19.03} & 19.97 & \ours{24.52} \\
Text rec.\ (BLEU) & 256 / 256  & 0.238 & -- & 0.541 & -- \\
\bottomrule
\end{tabular*}
\end{table}

\subsection{Task Performance versus SNR}
Fig.~\ref{fig:snr-sweep} reports task performance over the AWGN sweep from $-4$ to 12\,dB. On the three classification tasks, MSL stays within 0.3 points of its high-SNR accuracy across the whole sweep. Its margin over the reproduced U-DeepSC is largest where the channel is worst: 7.4 points at $-4$\,dB and 6.9 at 12\,dB on text classification, 4.4 and 2.4 on video sentiment, and 58.8 and 49.8 on image classification, where U-DeepSC reaches only 34.9--44.0\%. The U-DeepSC means include two text-classification seeds and one sentiment seed that did not converge. Without them, MSL leads by 3.3 and 2.5 points on text classification and by 2.5 and 0.4 on video sentiment. Image reconstruction and text reconstruction are the exceptions. MSL leads U-DeepSC only at $-4$\,dB, by 0.27\,dB PSNR and 0.33 BLEU. U-DeepSC overtakes it from $-2$\,dB on image reconstruction and from 0\,dB on text reconstruction, and reaches 24.47\,dB and 0.999 BLEU at 12\,dB, against 20.01\,dB and 0.644 for MSL. At 12\,dB, MSL also trails VQ-VAE-SC (22.04\,dB), DeepSC (0.757 BLEU), and SSCC on these two tasks. On VQA, MSL leads U-DeepSC by about 14 points across the sweep, and both curves vary by less than 2 points, whereas MU-SC gains 6.8 points over the same range.

The methods separate at the low-SNR end. SSCC shows the cliff effect of separate source--channel coding. It collapses to its floor at or below 0\,dB on every task, and from 2\,dB onward it matches or exceeds MSL on every task except image classification and video sentiment, at 2--1{,}365 times MSL's channel uses. Between $-4$ and 12\,dB, MSL loses at most 1.0 point on any classification or VQA task, whereas U-DeepSC loses 9.1 points on image classification. Part of this flatness comes from message length, because a longer message averages out more noise. The short prefixes stay robust too: with its first segment alone (16 channel uses), MSL's image classification loses 4.8 points over the same range, and with the first two segments (32 channel uses) only 1.0. The result is a flatter degradation profile rather than a higher ceiling. At 12\,dB, SSCC exceeds MSL on four tasks and U-DeepSC exceeds it on both reconstruction tasks, but MSL loses less on the way down.

\subsection{Block Fading}
Table~\ref{tab:rayleigh} replaces AWGN with Rayleigh block fading: one fade per message, equalized at the receiver, and no channel knowledge at the transmitter. MSL barely reacts to the fades. On the classification tasks and VQA, it loses at most 2.8 points at $-4$\,dB and at most 0.2 points at 12\,dB. U-DeepSC loses up to 5.3 points at $-4$\,dB, and MU-SC 4.9 points on VQA. The coded links behave differently. SSCC and VQ-VAE-SC gain slightly at $-4$\,dB, because some fades lift them above their decoding threshold, and they lose at 12\,dB. Under fading, MSL therefore overtakes SSCC on text classification at 12\,dB (80.4 vs.\ 78.9\%). On image reconstruction, fading costs MSL 1.11\,dB at $-4$\,dB and U-DeepSC 1.66\,dB.

    \begin{table}[t]
\centering
\caption{Task quality under AWGN and Rayleigh block fading, seed-0 models, so the AWGN columns differ slightly from the seed means of Table~\ref{tab:erasure_per_task}.}
\label{tab:rayleigh}
\scriptsize
\setlength{\tabcolsep}{3pt}
\begin{tabular*}{\columnwidth}{@{\extracolsep{\fill}}ll cc cc@{}}
\toprule
& & \multicolumn{2}{c}{$-4$\,dB} & \multicolumn{2}{c}{12\,dB} \\
\cmidrule(lr){3-4}\cmidrule(l){5-6}
\textbf{Task} & \textbf{Method} & AWGN & Rayleigh & AWGN & Rayleigh \\
\midrule
Text cls.\ (\%)   & SSCC      & 49.1 & 50.3 & \ours{81.5} & 78.9 \\
                  & U-DeepSC  & 77.4 & 73.4 & 78.5 & 78.5 \\
                  & MSL       & \ours{80.2} & \ours{79.7} & 80.5 & \ours{80.4} \\
\midrule
Video sent.\ (\%) & SSCC      & 60.3 & 61.1 & 82.9 & 81.1 \\
                  & U-DeepSC  & 80.2 & 76.1 & 82.3 & 82.1 \\
                  & MSL       & \ours{83.5} & \ours{82.0} & \ours{83.7} & \ours{83.6} \\
\midrule
Image cls.\ (\%)  & SSCC      & 10.0 & 13.0 & 92.2 & 85.6 \\
                  & VQ-VAE-SC & 10.0 & 12.7 & 86.6 & 80.4 \\
                  & U-DeepSC  & 39.2 & 33.9 & 50.7 & 49.7 \\
                  & MSL       & \ours{93.7} & \ours{90.9} & \ours{93.8} & \ours{93.8} \\
\midrule
Text rec.\ (BLEU) & SSCC      & 0.000 & 0.037 & \ours{1.000} & \ours{0.920} \\
                  & MSL       & \ours{0.486} & \ours{0.354} & 0.644 & 0.627 \\
\midrule
Image rec.\ (dB)  & SSCC      & 12.50 & 13.36 & \ours{36.15} & \ours{34.27} \\
                  & VQ-VAE-SC & 11.42 & 11.80 & 22.05 & 21.19 \\
                  & U-DeepSC  & 19.03 & 17.37 & 24.52 & 23.84 \\
                  & MSL       & \ours{19.28} & \ours{18.17} & 20.01 & 19.92 \\
\midrule
VQA (\%)          & SSCC      & 24.0 & 24.9 & \ours{49.9} & \ours{47.8} \\
                  & MU-SC     & 33.1 & 28.2 & 40.1 & 39.4 \\
                  & U-DeepSC  & 31.0 & 27.2 & 32.7 & 32.5 \\
                  & MSL       & \ours{45.4} & \ours{42.7} & 46.4 & 46.2 \\
\bottomrule
\end{tabular*}
\end{table}

\begin{figure*}[t]
  \centering
  \includegraphics[width=\textwidth]{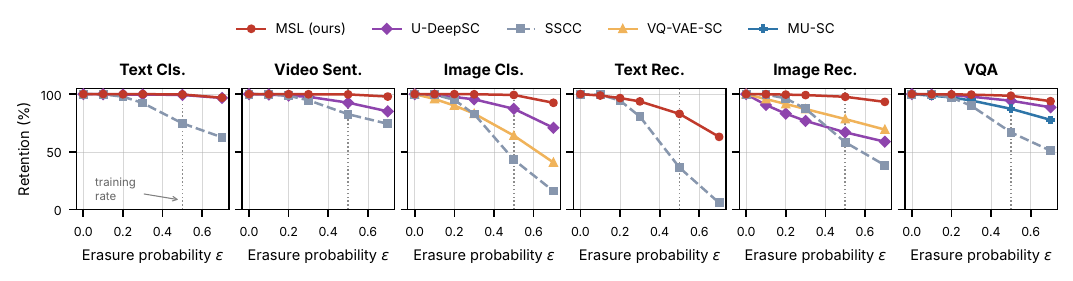}
  \caption{Share of the full-delivery score each method keeps as the segment-erasure probability grows at 6\,dB.}
  \label{fig:erasure_sweep}
\end{figure*}
\subsection{Erasure Robustness}
The lower rows of Table~\ref{tab:erasure_per_task} drop each segment with probability 0.5. MSL keeps 96.3\% of its full-delivery score on average over the six tasks, and at least 97.7\% on five of them. Text reconstruction is the exception at 82.9\%, because its autoregressive decoder must recover every token. U-DeepSC keeps 66.9--99.4\%, with a mean of 88.1\% over the five tasks where it was measured, against 99.0\% for MSL on the same tasks. The other baselines lose more. MU-SC keeps 87.4\% on VQA, VQ-VAE-SC 64.1\% on image classification and 78.4\% on image reconstruction, and SSCC 36.3--82.6\%, because its coded message decodes only when at most three of its eight blocks are lost. Erasure can therefore reverse the ranking. With full delivery, U-DeepSC leads MSL on image reconstruction (23.68 vs.\ 19.95\,dB), whereas under erasure MSL leads U-DeepSC (19.50 vs.\ 15.85\,dB). Only SSCC stays ahead of MSL there (21.09\,dB), at 16 times MSL's channel uses. Fig.~\ref{fig:erasure_sweep} varies the erasure probability from 0 to 0.7. MSL's curves stay nearly flat on five tasks. At $\varepsilon = 0.7$, beyond the training rate of 0.5, it still keeps at least 92.5\% of its quality on those tasks. U-DeepSC's image reconstruction drops to 90.6\% at $\varepsilon = 0.1$ and to 58.8\% at $\varepsilon = 0.7$, and its image classification to 70.8\%.

\begin{figure*}[t]
  \centering
  \includegraphics[width=\linewidth]{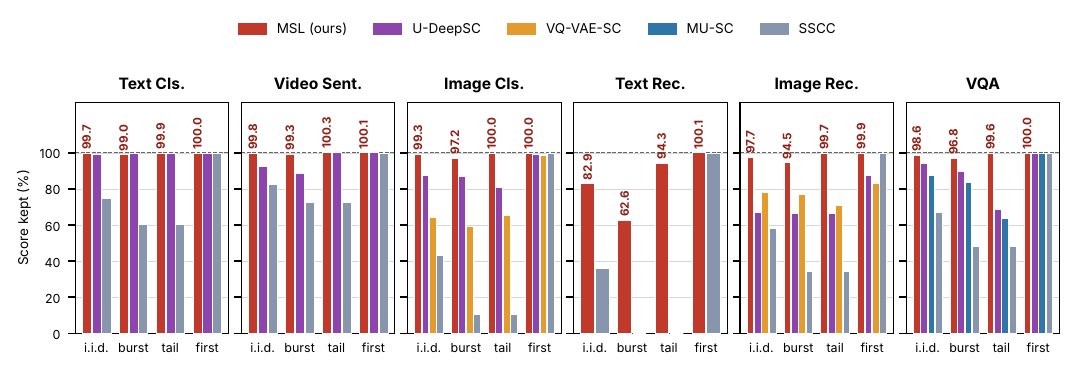}
  \caption{Share of the full-delivery score each method keeps at 6\,dB under four erasure patterns: i.i.d.\ segment loss with probability 0.5, one contiguous burst, loss of the last half of the message, and loss of the first segment or block. Values slightly above 100\% lie within the variation over the ten noise and erasure draws.}
  \label{fig:erasure_patterns}
\end{figure*}

Fig.~\ref{fig:erasure_patterns} changes which segments are lost, and isolates what the ordering contributes. When the channel removes the tail, half of the message, MSL keeps at least 94.3\% on every task, because the lost segments carry only refinements. The same tail loss leaves U-DeepSC with 66.4\% on image reconstruction and 68.6\% on VQA, and MU-SC with 63.5\% on VQA. A single burst that destroys 83\% of MSL's channel uses still leaves at least 94.5\% on five tasks. Even the most important segment can be lost: without its first segment, MSL keeps at least 99.9\% on every task, because the punctured-prefix training lets the decoder infer it from the later segments.

\subsection{Performance over a 5G NR Link}\label{sec:5g}
\begin{figure*}[!t]
    \centering
    \includegraphics[width=\textwidth]{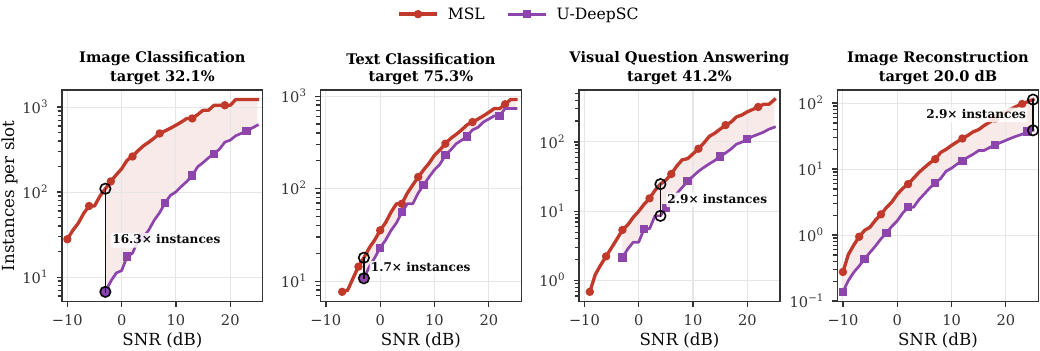}
    \caption{Instances per slot at the target quality versus average SNR. Markers indicate the maximum relative gain.}
    \label{fig:5g_savings}
\end{figure*}
\begin{figure*}[!t]
    \centering
    \includegraphics[width=\textwidth]{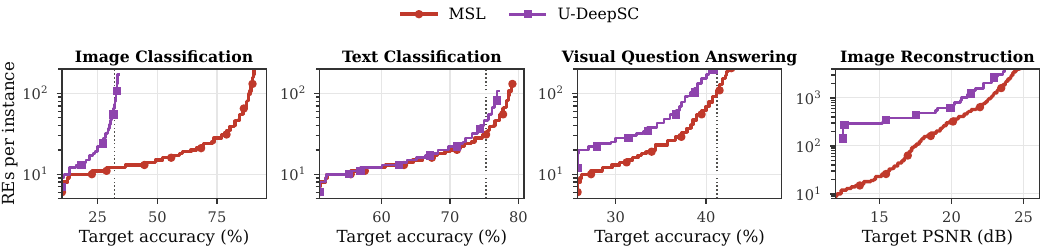}
    \caption{Required REs per instance versus target quality at 10\,dB. Dotted lines indicate the task targets.}
    \label{fig:5g_tradeoff}
\end{figure*}

\begin{table}[!t]
\centering
\caption{Radio resources saved by MSL against U-DeepSC under block fading, one Rayleigh fade per message, no CSI, in \%. One shot: no retransmission. HARQ: up to four transmissions, half the users moving and half static.}
\label{tab:5g_fading}
\footnotesize
\begin{tabular*}{\columnwidth}{@{\extracolsep{\fill}}l cccccc@{}}
\toprule
 & \multicolumn{3}{c}{One shot} & \multicolumn{3}{c}{HARQ} \\
\cmidrule(lr){2-4}\cmidrule(lr){5-7}
SNR & 0\,dB & 10\,dB & 20\,dB & 0\,dB & 10\,dB & 20\,dB \\
\midrule
Image cls. & 94 & 84 & 61 & 88 & 75 & 53 \\
Text cls. & 35 & 30 & 15 & 23 & 15 & 9 \\
Video sent. & 91 & 84 & 75 & 83 & 73 & 66 \\
VQA & 64 & 52 & 60 & 60 & 53 & 54 \\
Image rec. & 60 & 55 & 63 & 63 & 63 & 67 \\
\bottomrule
\end{tabular*}
\par\smallskip
\parbox{\columnwidth}{\scriptsize Targets $\tau_k$: Image cls. 32.1\%; Text cls. 75.3\%; Video sent. 74.3\%; VQA 41.2\%; Image rec. 20.0\,dB.}
\end{table}

\subsubsection{Radio Resources at Equal Quality} Fig.~\ref{fig:5g_savings} shows the number of instances transmitted per slot at the target quality. Wherever both methods meet the target, MSL saves 50--94\% of the radio resources on image classification, 70--91\% on video sentiment, 52--65\% on VQA, 52--66\% on image reconstruction, and 10--38\% on text classification (Table~\ref{tab:5g_fading}). The gains are largest where MSL's quality lies far above the target, as on image classification and video sentiment, because MSL can then afford a shorter prefix.

Below $-3$\,dB, U-DeepSC no longer meets the target on any task except image reconstruction, whereas MSL still reaches the target down to $-10$\,dB on image classification, $-9$\,dB on VQA and $-7$\,dB on text classification.

Fig.~\ref{fig:5g_tradeoff} fixes the SNR at 10\,dB and varies the target. U-DeepSC's cost remains flat while its single message suffices, and it rises steeply when the target requires finer quantization or stronger coding; beyond its best achievable score, it has no operating points left. MSL's prefix adds the operating points in between. At the target, MSL needs 30--84\% fewer REs than U-DeepSC on all five tasks, because it sends only as much of its prefix as the target requires, at coarse quantization. For example, it sends one segment of image classification at 1 bit per coordinate, where U-DeepSC sends its 16 values at 3 bits, and five of eight segments of image reconstruction at 2 bits, where U-DeepSC sends 1{,}024 values at 1 bit.

\begin{figure}[!t]
    \centering
    \includegraphics[width=\linewidth]{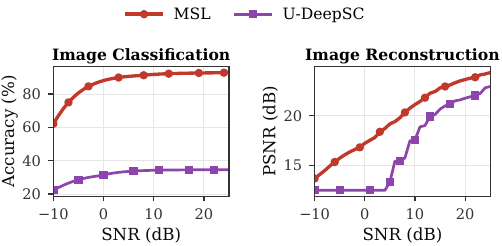}
    \caption{Task quality at equal bandwidth (480 REs per instance).}
    \label{fig:5g_bandwidth}
\end{figure}

\begin{figure}[!t]
    \centering
    \includegraphics[width=\linewidth]{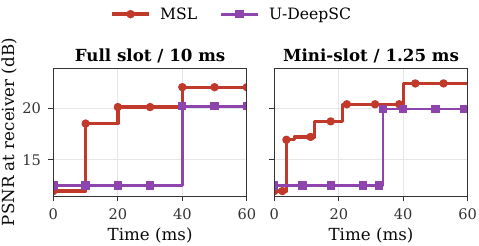}
    \caption{Reconstruction PSNR over time (latency) at 12\,dB under full-slot (left) and mini-slot (right) scheduling.}
    \label{fig:5g_latency}
\end{figure}

\subsubsection{Quality and Latency at Equal Bandwidth} Fig.~\ref{fig:5g_bandwidth} compares the task quality achieved by each method with its best operating point that fits, under the same radio resource cost, 480 REs per instance. The figure shows the two image tasks, which mark the extreme cases. The other tasks follow the same trend with smaller margins, as MSL leads from $-5$\,dB upwards, at 10\,dB by 1.8 points on text classification, 2.9 on VQA and 8.2 on video sentiment. On image classification, MSL leads by 56--58 points at 0\,dB, with 91.8\% vs. 34.3\% at 10\,dB. On image reconstruction, U-DeepSC's 1{,}024-value message delivers nothing below 5\,dB, whereas MSL sends a shorter prefix and holds a PSNR of 17.2\,dB at 0\,dB; at 10\,dB, MSL leads by 3.6\,dB.

\begin{figure}[!t]
    \centering
    \includegraphics[width=\linewidth]{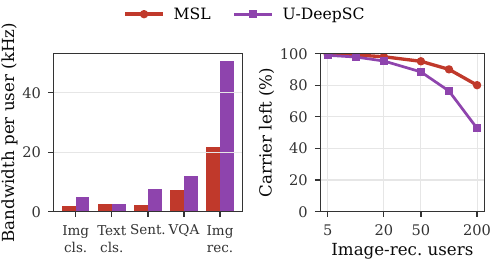}
    \caption{Average bandwidth per user (left) and remaining spectrum versus the number of image-reconstruction users (right) in a UMi cell.}
    \label{fig:5g_cell}
\end{figure}
\begin{table*}[t]
\centering
\caption{Ablation of the realization techniques of Section~\ref{sec: System Realization and Adaptive Mechanisms}.
Row~1 is the core MSL; row~8 is MSL with all three techniques. Each technique has its own color: \colorbox{lecol}{lightweight encoder}; \colorbox{mrcol}{masked reconstruction}; \colorbox{aocol}{AoII adaptive tolerance}.}
\label{tab:ablation}
\setlength{\tabcolsep}{2.0pt}
\scriptsize
\begin{tabular*}{\textwidth}{@{\extracolsep{\fill}}cl ccc cc cc c cccccc@{}}
\toprule
& & \multicolumn{3}{c}{\textbf{Technique enabled}}
& \multicolumn{2}{c}{\textbf{Efficiency}} & \multicolumn{2}{c}{\textbf{Robustness}} & \textbf{Timeliness}
& \multicolumn{6}{c}{\textbf{Task quality} (all segments delivered)} \\
\cmidrule(lr){3-5}\cmidrule(lr){6-7}\cmidrule(lr){8-9}\cmidrule(lr){10-10}\cmidrule(l){11-16}
\textbf{\#} & \textbf{Configuration} & \cellcolor{lecol}\shortstack{Light-\\weight\\enc.\ (LE)}
& \cellcolor{mrcol}\shortstack{Masked\\recon.\\ (MR)}
& \cellcolor{aocol}\shortstack{AoII\\adaptive\\tolerance}
& \shortstack{Params\\(M)\,$\downarrow$} & \shortstack{GFLOPs\\$\downarrow$}
& \shortstack{Erasure\\retention\\(\%)\,$\uparrow$} & \shortstack{Masked-\\input ret.\\(\%)\,$\uparrow$}
& \shortstack{AoII\\(slots)\\$\downarrow$}
& \shortstack{\textbf{Text Cls.}\\{\footnotesize$\{\mathrm{t}\}$}\\Acc.\ (\%)}
& \shortstack{\textbf{Video Sent.}\\{\footnotesize$\{\mathrm{t},\mathrm{a},\mathrm{v}\}$}\\Acc.\ (\%)}
& \shortstack{\textbf{Image Cls.}\\{\footnotesize$\{\mathrm{v}\}$}\\Acc.\ (\%)}
& \shortstack{\textbf{Text Rec.}\\{\footnotesize$\{\mathrm{t}\}$}\\BLEU}
& \shortstack{\textbf{Image Rec.}\\{\footnotesize$\{\mathrm{v}\}$}\\PSNR (dB)}
& \shortstack{\textbf{VQA}\\{\footnotesize$\{\mathrm{v},\mathrm{t}\}$}\\Acc.\ (\%)} \\
\midrule
1 & \textbf{MSL (core)} &  &  &  &
 149.0 & 1.55 & \textbf{97.0} & 58.2 & 14.0 & 80.8 & 83.7 & 93.4 & 0.139 & 20.44 & 46.8 \\
\midrule
2 & + LE & \cellcolor{lecol}\ding{51} &  &  &
 \cellcolor{lecol}\textbf{112.9} & \cellcolor{lecol}\textbf{0.55} & 97.0 & 60.8 & 13.8 & 80.8 & 83.7 & 94.1 & 0.139 & 20.36 & 47.0 \\
3 & + MR &  & \cellcolor{mrcol}\ding{51} &  &
 149.0 & 1.55 & 96.3 & \cellcolor{mrcol}\textbf{82.7} & 14.0 & 80.3 & 83.9 & 94.2 & 0.627 & 20.32 & 45.7 \\
4 & + AoII &  &  & \cellcolor{aocol}\ding{51} &
 149.0 & 1.55 & 97.0 & 58.2 & \cellcolor{aocol}\textbf{11.2} & 80.8 & 83.7 & 93.4 & 0.139 & 20.44 & 46.8 \\
\midrule
5 & + LE + MR & \cellcolor{lecol}\ding{51} & \cellcolor{mrcol}\ding{51} &  &
 \cellcolor{lecol}\textbf{112.9} & \cellcolor{lecol}\textbf{0.55} & 96.3 & \cellcolor{mrcol}\textbf{83.1} & 13.8 & 80.3 & 83.9 & 93.8 & 0.627 & 19.95 & 46.3 \\
6 & + LE + AoII & \cellcolor{lecol}\ding{51} &  & \cellcolor{aocol}\ding{51} &
 \cellcolor{lecol}\textbf{112.9} & \cellcolor{lecol}\textbf{0.55} & 97.0 & 60.8 & \cellcolor{aocol}\textbf{10.9} & 80.8 & 83.7 & 94.1 & 0.139 & 20.36 & 47.0 \\
7 & + MR + AoII &  & \cellcolor{mrcol}\ding{51} & \cellcolor{aocol}\ding{51} &
 149.0 & 1.55 & 96.3 & \cellcolor{mrcol}\textbf{82.7} & \cellcolor{aocol}\textbf{11.4} & 80.3 & 83.9 & 94.2 & 0.627 & 20.32 & 45.7 \\
\midrule
8 & \textbf{MSL + all three} & \cellcolor{lecol}\ding{51} & \cellcolor{mrcol}\ding{51} & \cellcolor{aocol}\ding{51} &
 \cellcolor{lecol}\textbf{112.9} & \cellcolor{lecol}\textbf{0.55} & 96.3 & \cellcolor{mrcol}\textbf{83.1} & \cellcolor{aocol}\textbf{10.6} & 80.3 & 83.9 & 93.8 & 0.627 & 19.95 & 46.3 \\
\midrule
& \textbf{Row 8 vs.\ row 1} & & & &
 \cellcolor{lecol}\textbf{\better{\downarrow}{24\,\%}} & \cellcolor{lecol}\textbf{\better{\downarrow}{65\,\%}} & \worse{\downarrow}{0.7} & \cellcolor{mrcol}\textbf{\better{\uparrow}{24.9}} & \cellcolor{aocol}\textbf{\better{\downarrow}{24\,\%}} & \worse{\downarrow}{0.5} & \better{\uparrow}{0.2} & \better{\uparrow}{0.4} & \better{\uparrow}{0.488}$^{\dagger}$ & \worse{\downarrow}{0.49} & \worse{\downarrow}{0.5} \\
\bottomrule
\end{tabular*}
\par\smallskip
\parbox{\textwidth}{\scriptsize
One $G=7$ model per row and task, seed 0, the epoch with the best 12\,dB score. Params: deployed parameters of the six per-task models, summed; GFLOPs: one sample, full message, mean over the six tasks. Erasure retention: score with each segment lost with probability 0.5 / score with all segments (6\,dB, ten draws), mean over tasks; it comes from the MSL core, and no technique changes it by more than 0.7 points. Masked-input retention: the same with half the input units (image patches, text tokens, MOSEI frames) hidden from the encoder. AoII: mean age of incorrect information over the four classification tasks (source change rate 0.05, $-4$\,dB, segment erasure 0.25), at the channel uses of the fixed tolerance $\eta=0.01$: rows without the adaptive tolerance use that fixed rule; rows with it use the best $\eta(A)=\eta_0e^{-\kappa A}$ within the same channel uses. Last line: the arrow gives the direction of the change from row~1 to row~8; green marks an improvement and red a loss. Changes are relative for parameters, GFLOPs and AoII, and in points (BLEU, dB) otherwise. 
$^{\dagger}$Text reconstruction learns slowly without masked reconstruction and is still improving at the end of its 30-epoch budget (BLEU at 12\,dB 0.04 at epoch 18, 0.14 at epoch 30, against 0.53 and 0.64 with it).}
\end{table*}
We evaluate the effect of segmentation on latency using image reconstruction as shown in Fig.~\ref{fig:5g_latency}. With one full-slot allocation every 10\,ms, MSL's receiver achieves 18.5\,dB PSNR after the first allocation and 20.1\,dB after 20\,ms, whereas U-DeepSC requires four allocations (i.e., 40\,ms) before the decoder receives the full embedding. With 2-symbol mini-slots every 1.25\,ms, the first segment of MSL's embedding arrives after 3.75\,ms (16.9\,dB), whereas U-DeepSC requires 33.75\,ms to deliver its full embedding. MSL exceeds U-DeepSC's final quality (19.9\,dB) after 21.25\,ms, i.e., 12.5\,ms earlier. MSL also ends higher, at 23.0\,dB against 20.2\,dB with full slots and 23.4 against 19.9\,dB with mini-slots. The finer granularity in mini-slot scheduling also changes which MCS maximizes the average, so the final qualities differ slightly between the two allocations.
\begin{figure*}[htp]
    \centering
    \includegraphics[width=\linewidth]{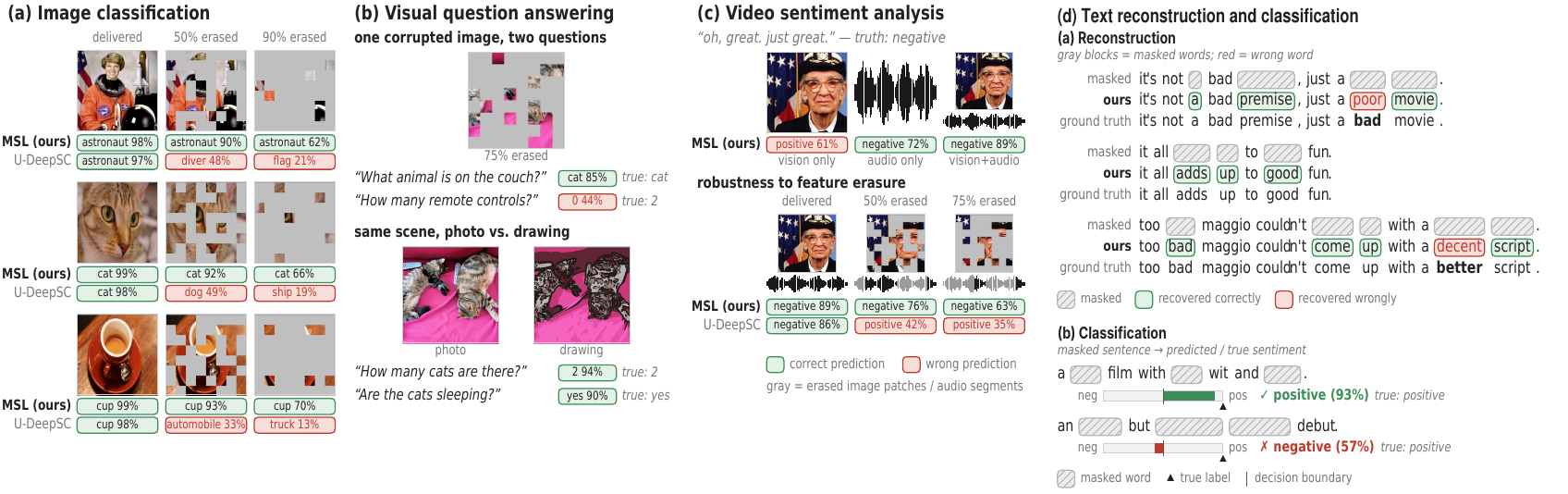}
    \caption{Qualitative evaluation of MSL across four tasks:
    (a) image classification under feature erasure,
    (b) visual question answering including photographic versus drawn renderings,
    (c) video sentiment analysis with modality ablation and feature erasure,
    and (d) text reconstruction and classification under word masking.
    Green and red indicate correct and incorrect predictions or reconstructions,
    respectively, while gray indicates erased features or masked words.}
    \label{fig:All}
\end{figure*}
\subsubsection{Retransmissions} The preceding experiments assume a single transmission attempt per message. To evaluate the impact of retransmissions on resource efficiency, we introduce HARQ with up to four transmissions per TB. Under this setting, MSL saves 7--88\% of radio resources across all tasks from 0 to 25\,dB. Table~\ref{tab:5g_fading} provides values at representative SNR levels. Although retransmissions reduce the relative gains on image classification, text classification, and video sentiment, MSL remains more resource-efficient across all evaluated SNRs.

\subsubsection{Spectrum Use in a Shared Cell} Users are uniformly distributed across a UMi cell with a 20\,MHz uplink carrier and stream 30 instances per second. Every 100\,ms, the base station allocates whole resource blocks using the most resource-efficient operating point satisfying each user's quality target at its average SNR. Fig.~\ref{fig:5g_cell} (left) shows that MSL reduces average per-user bandwidth across all tasks except text classification, where both methods require 2.6\,kHz, near the minimum grant of 2.0\,kHz. For image reconstruction, MSL requires 21.7\,kHz versus 50.7\,kHz for U-DeepSC. For video sentiment, image classification, and VQA, MSL saves 39--70\% while serving all users, whereas U-DeepSC excludes the 2\% with the weakest links from its averages. Finally, we load the cell with users for image reconstruction, the most demanding task. With 100 and 200 image-reconstruction users (Fig.~\ref{fig:5g_cell}, right), MSL leaves 90.0\% and 80.0\% of the carrier available for other traffic, respectively, versus 76.3\% and 52.7\% for U-DeepSC.

\subsection{Ablation}

Table~\ref{tab:ablation} adds the realization techniques to the core MSL of row~1, alone and in combination. The lightweight encoder (row~2) is a pure cost reduction: parameters fall from 149.0 to 112.9\,M (24\% fewer) and GFLOPs from 1.55 to 0.55 (65\% fewer), while every task moves by at most 0.7 points. Masked reconstruction (row~3) targets input that never reached the encoder. With half the input units hidden, retention rises from 58.2\% to 82.7\%. It leaves segment-erasure retention nearly unchanged (97.0 vs.\ 96.3\%), so masked reconstruction does not drive erasure robustness. It also speeds up text reconstruction learning, with BLEU rising from 0.139 to 0.627 within the same 30-epoch budget. Its effect on the other tasks is small and mixed: VQA loses 1.1 points and text classification 0.5, whereas image classification gains 0.8 and video sentiment 0.2. The AoII-adaptive tolerance (row~4) lowers the mean age of incorrect information from 14.0 to 11.2 slots (20\% lower) at the same channel cost. It leaves every quality column unchanged, as expected for a transmission policy that is separate from the embedding. The three techniques compose without interfering. Against the core of row~1, MSL with all three (row~8) uses 24\% fewer parameters and 65\% fewer GFLOPs, keeps 83.1\% instead of 58.2\% of its quality when half the input is missing, and lowers the AoII by 24\%, from 14.0 to 10.6 slots. Meanwhile, it keeps 96.3\% of its quality under segment erasure, and every task other than text reconstruction stays within 1.1 points of row~1.

\subsection{Qualitative Behavior}\label{sec:qualitative}

Fig.~\ref{fig:All} illustrates how the degradation quantified above manifests at the output. Fig.~\ref{fig:All}(a) contrasts the two systems directly under increasing erasure: U-DeepSC commits to confidently incorrect labels, reaching 49\% confidence on wrong classes at 50\% erasure before collapsing to near-random predictions, while MSL retains the correct label throughout and sheds confidence smoothly. VQA on a 75\%-erased image (Fig.~\ref{fig:All}(b)) answers the category question correctly but fails the counting question on the same input. Erasure thus removes the fine spatial detail that counting needs, while the coarse identity carried by the early segments survives. In this example, the model also answers correctly for both a photographic and a drawn rendering of the scene. Finally, the video sentiment example (Fig.~\ref{fig:All}(c)) shows fusion correcting a misleading modality rather than merely averaging: on a sarcastic utterance, the vision stream alone predicts the wrong sentiment at 61\%, audio alone is correct at 72\%, and the fused prediction is correct at 89\%, a margin that persists to 75\% erasure where U-DeepSC has already flipped. Text reconstruction errors in Fig.~\ref{fig:All}(d) are semantic near-misses rather than corruption: the decoder substitutes ``poor'' for ``bad'' and ``decent'' for ``better,'' preserving sentence structure and sentiment, and the single classification error shown carries the lowest confidence in the panel. BLEU therefore understates these reconstructions. Measured by the BERT-based sentence similarity of~\cite{xie2021deepsc}, MSL scores 0.961 at 12\,dB and 0.937 under 50\% segment erasure, and it recovers 32.2\% of the sentences exactly at 12\,dB.

\section{Conclusion}
This paper proposes the MSL framework, which shows that a semantic embedding can be ordered during training so that each prefix solves the task and each subsequent segment refines it. Goal-oriented semantic communication degrades along two axes, rate and erasure, and MSL handles each with its own mechanism. Along the rate axis, a single trained model offers seven operating points, allowing MSL to flexibly adapt to bandwidth, latency, or channel quality without retraining. Along the erasure axis, the channel could remove any segments with equal probability, and the simple ordering cannot recover the losses. MSL therefore empowers the decoder by training on punctured prefixes; in this way, it retains 96.3\% of its full-delivery quality on average with a segment loss probability of 0.5. On a 5G NR link model with block fading, MSL needs fewer radio resources than U-DeepSC at equal quality on all five tasks evaluated, with savings from 10\% on text classification to 94\% on image classification. Its receiver can progressively improve with each segment instead of waiting for the complete message.

\textbf{Limitations.} The ordering guarantee covers prefix truncation only. Robustness to interior losses comes from the punctured-prefix objective and is shown empirically, without a theoretical guarantee. At 12\,dB, MSL trails SSCC and U-DeepSC on both reconstruction tasks.


\end{document}